\documentclass[11pt,a4paper,leqno]{article}
\usepackage[T1]{fontenc}
\usepackage[margin=30mm]{geometry}
\usepackage{amsmath,amssymb,amsthm,mathtools}
\usepackage{graphicx,booktabs,array}
\usepackage[numbers,sort&compress]{natbib}
\usepackage[hidelinks]{hyperref}
\usepackage[section]{placeins}
\usepackage{enumitem}

\numberwithin{equation}{section}
\newtheorem{theorem}{Theorem}[section]
\newtheorem{proposition}[theorem]{Proposition}
\newtheorem{lemma}[theorem]{Lemma}

\theoremstyle{definition}
\newtheorem{definition}[theorem]{Definition}
\theoremstyle{remark}

\newcommand{\E}{\mathbb E}

\newcommand{\dd}{\,\mathrm d}
\newcommand{\eqd}{\overset{\mathrm d}=}
\newcommand{\tod}{\xrightarrow{\mathrm d}}
\newcommand{\Var}{\operatorname{Var}}

\newcommand{\sgn}{\operatorname{sign}}
\newcommand{\SPD}{\operatorname{SPD}}
\newcommand{\LN}{\operatorname{LN}}
\newcommand{\tauLN}{\tau_{\mkern2mu\scalebox{0.8}{$\scriptscriptstyle\mathrm{LN}$}}}
\newcommand{\TM}{{\mkern2mu\scalebox{0.8}{$\scriptscriptstyle\mathrm{TM}$}}}
\newcommand{\LNN}{{\mkern2mu\scalebox{0.8}{$\scriptscriptstyle\mathrm{LNN}$}}}
\newcommand{\FG}{{\scalebox{0.9}{$\scriptscriptstyle\mathrm{FG}$}}}
\newcommand{\GG}{\operatorname{GG}}

\title{Fractional distributions and polynomially tilted stable law}

\author{Stephen H. Lihn\textsuperscript{1,2}\thanks{Email:
\href{mailto:stevelihn@gmail.com}{\texttt{stevelihn@gmail.com}}.
This paper is dedicated to Professor John M. Mulvey for his 80th birthday in October of 2026, and to ORFE where I spent a decade there.
I thank him for his guidance and unwavering support in the past decade.
Disclaimer: I am a quant researcher at Atom Investors LP. This work is not related to
Atom's business. I co-advise the PhD group with Professor John M. Mulvey at ORFE.
But I am not a faculty of the University.}\\[0.5em]
\small \textsuperscript{1}Atom Investors LP, Austin, TX 78746, USA\\[0.5em]
\small \textsuperscript{2}Department of Operations Research and Financial Engineering\\
\small Princeton University, NJ 08544, USA}

\date{Dec 7, 2026; v1.1}

\begin{document}
\maketitle
\begin{abstract}
Fractional distribution families can be organized around the
polynomially tilted positive stable variable.
We give an explicit parameter mapping for fractional gamma and fractional chi variables, 
relating degrees of freedom to the polynomial tilt exponent. 
A reciprocal transformation yields the characteristic branch with negative degrees of freedom.
Under a joint parameter limit in which the magnitude of the degrees of freedom tends to infinity and the logarithmic variance converges to a positive finite limit, the centered logarithm of fractional chi converges to a normal variable. 
Its infinitely divisible representation also yields a classical tempered-stable approximation of index one.
A Gaussian scale mixture with fractional-chi precision produces the
generalized symmetric $\alpha$-stable law (GSaS), with stability index 
$\alpha$ and degrees-of-freedom parameter $k$.
It includes symmetric $\alpha$-stable (SaS), Student's $t$, and exponential-power laws.
In the continuous domain of finite excess kurtosis $\gamma_2$ and central density,
we describe the GSaS shape using the density-moment coordinates $v_1 = \tfrac14\log(1+\gamma_2/3)$ and
$ v_2 = \tfrac23\log(\sqrt{2\pi}\,\SPD)$, where
$\SPD$ is the peak density multiplied by the standard deviation.
Both $\pm k$ branches lie in the first quadrant of this diagram and share a lognormal-normal
limiting boundary on the diagonal $v_1=v_2$.
We use this diagram to fit symmetric approximations to return distributions
for several financial assets and the bull and bear regimes 
of the the S\&P 500 index (SPX).
These examples illustrate GSaS calibration for synthetic return generation across assets
and regimes with high excess kurtosis, pronounced central peaks, or large fitted $|k|$.
\end{abstract}


\section{Introduction}\label{sec:intro}

The fractional distribution families were developed to model financial
asset returns with high excess kurtosis and/or pronounced central peaks.
Capturing these features is also relevant when fitted models are used to generate
synthetic returns for training or pretraining machine-learning models
\cite{Nie2026}. The GSaS family has two shape parameters, the index
$\alpha$ and the degrees of freedom $k$, which describe central
concentration and tail weight \cite{Lihn2024}. Where the fourth moment and central density
are finite, these parameters allow excess kurtosis and standardized peak
density to vary more independently than in the Student family. This paper
develops the distributional construction and illustrates its flexibility
through symmetric return-distribution fits, including cases with large
fitted $|k|$.

Let $S_a$, $0<a<1$, be a positive stable random variable with density $g_a(x), x\ge 0$, having Laplace transform
\begin{equation}\label{eq:stable-laplace}
  \E[e^{-tS_a}]=e^{-t^a},\qquad t\geq 0.
\end{equation}

For a polynomial tilt parameter $b>-a$, define $T_{a,b}$ to be a random
variable whose density is proportional to $x^{-b}g_a(x)$.
This two-parameter family appears in the work of Pitman and Yor
\cite{PitmanYor1997, Pitman2006}, and its exact sampling was developed by Devroye
\cite{Devroye2009}. Introducing a nonzero real power parameter $c$ gives
the three-parameter family $T_{a,b}^{-c}$. This transformation connects the tilted-stable
representation to the fractional-gamma density we developed using the
M-Wright functions \eqref{eq:wright} \cite{LihnBook}.

Our starting point is the following distributional identity for the
fractional-gamma (FG) family:

\begin{equation}\label{eq:main-map}
  X_{\FG} \sim \mathfrak{N}_a(\sigma,d,p)
  \quad\Longleftrightarrow\quad
  X_{\FG} \eqd\sigma \, T_{a,ad/p}^{-a/p}.
\end{equation}
Here $\sigma>0$, $p\ne0$, and $d/p>-1$. The parameters $\sigma$, $d$,
and $p$ play roles analogous to those in the generalized gamma family
$\GG(\sigma,d,p)$; see Section~\ref{sec:fg-gg} for its relation to
fractional gamma.
The degrees-of-freedom parameter $d$ enters through
the polynomial tilt $b=ad/p$. This representation constructs fractional
gamma by polynomial tilting, taking the power $-a/p$, and scaling by $\sigma$.

Hence, FG not only has a well-defined random variable representation,
density function, moment formula, but Devroye also supplies its sampling algorithm \cite{Devroye2009}.

A principal subfamily of FG is fractional chi. We denote its random
variable by $V_{\alpha,k}$, where $\alpha\in(0,2]$ is the stability index
and $k$ is the degrees-of-freedom parameter. The ordinary branch has
$k>\max(0,1-\alpha)$, and a reciprocal transformation yields the
characteristic branch with $k<0$. At $\alpha=1$, the ordinary branch gives
$V_{1,k}\eqd\chi_k/\sqrt{k}$ for all $k>0$.

Let $\zeta=\sgn(k)$ and
\begin{equation}\label{eq:z-intro}
  z=\begin{cases}k-1,&k>\max(0,1-\alpha),\\ |k|,&k<0.\end{cases}
\end{equation}
Both branches admit the unified representation
\begin{equation}\label{eq:fcm-map-intro}
  V_{\alpha,k}\eqd\sigma_{\alpha,|k|}^\zeta \,
                   T_{\alpha/2,z/2}^{-\zeta/2},
\end{equation}
where $\sigma_{\alpha,r}=r^{1/2-1/\alpha}/\sqrt{2}$, as in
\eqref{eq:sigma}. This normalization fixes the scales of the classical
special cases. The sign $\zeta$ selects the branch and determines the
power $-\zeta/2$, while $z$ determines the polynomial tilt $z/2$.
At $\alpha=2$, the representation is interpreted using $T_{1,b}=1$.

The generalized symmetric $\alpha$-stable law (GSaS) is
a Gaussian scale mixture with fractional-chi precision:
\begin{equation}\label{eq:gsas-intro}
  \frac{Z}{V_{\alpha,k}}\sim L_{\alpha,k},
\end{equation}
where $Z\sim N(0,1)$ is independent of $V_{\alpha,k}$ and $L_{\alpha,k}$
denotes the GSaS law. The family includes the symmetric $\alpha$-stable (SaS) law at
$k=1$, Student's $t_k$ at $\alpha=1$ with $k>0$, and the
exponential-power law at $k=-1$.

\begin{figure}[tbp]
\centering
\includegraphics[width=.93\textwidth]{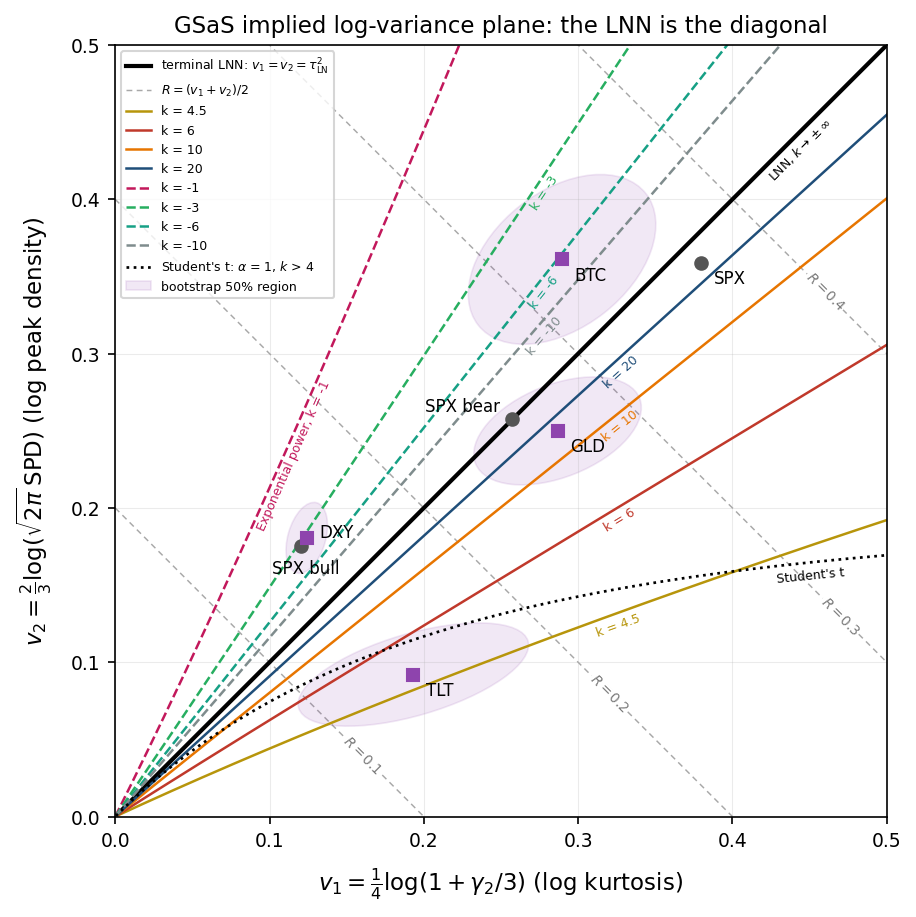}
\caption{The GSaS implied-log-variance diagram. The diagonal
$v_1=v_2=\tauLN^2$ is the LNN boundary from Theorem~\ref{thm:lnn};
positive-$k$ curves lie below it and negative-$k$ curves above it.
The dotted curve represents Student's $t$. Gray dashed lines show
contours of $R=(v_1+v_2)/2$, which equals the logarithmic mixing variance
$\tauLN^2$ on the LNN boundary; the origin is the Gaussian reference.
Purple squares mark GLD, TLT, BTC (Bitcoin), and DXY, while black dots mark SPX
and its bull and bear subsets. Sample periods are listed in
Table~\ref{tab:data}. Shaded 50\% bootstrap regions indicate sampling
uncertainty in the estimated coordinates.}
\label{fig:plane}
\end{figure}

For applications, the GSaS implied-log-variance diagram in
Figure~\ref{fig:plane} provides a common coordinate system for comparing
distributional shapes and calibrating the model. It displays the two GSaS
branches and their shared lognormal-normal boundary, together with
estimates based on daily returns for the S\&P 500 index (SPX), the gold
exchange-traded fund (GLD), the long-term U.S. Treasury bond ETF (TLT),
Bitcoin (BTC), and the U.S. Dollar Index (DXY). The figure also shows
separate estimates for the SPX bull and bear regimes. This connects the
theoretical shape space to empirical fitting across asset classes and
regimes.

\subsection{Outline and conventions}
Section~\ref{sec:tilt} records the tilted stable variable, its Mellin transform,
and the tilted Kanter representation. 
Section~\ref{sec:fg} describes the fractional gamma distribution.
Section~\ref{sec:fcm} establishes the fractional chi distribution.
Section~\ref{sec:gsas} constructs GSaS and derives the associated
fractional-F law.

Section~\ref{sec:limits} derives the L\'evy measure and tempered-stable
approximation for the logarithm of fractional chi, and develops the
lognormal-normal limit and density-moment diagram for GSaS.
Section~\ref{sec:applications} presents symmetric GSaS fits to SPX bull
and bear regimes, which motivated this work, and to return distributions
across several asset classes.

Unless dependence is explicitly specified, variables combined in a
distributional identity are independent. We write $Z\sim N(0,1)$ and
$\phi$ for the standard normal density. The main notation is collected below:
\begin{itemize}[itemsep=1pt,parsep=1pt]
    \item $S_a$: positive stable variable with Laplace transform $e^{-t^a}$;
    $g_a$: its density.
    \item $T_{a,b}$: polynomially tilted stable variable with density $f_{a,b}$;
    $T_{a,b}^{-c}$: its power transform.
    \item $H_a(q)=\E[S_a^{-q}]$: the stable moment function in \eqref{eq:H}.
    \item $X_{\FG}\sim\mathfrak{N}_a(\sigma,d,p)$: fractional-gamma variable;
    $\mathfrak{N}_a(x;\sigma,d,p)$: its density.
    \item $V_{\alpha,k}\sim\bar\chi_{\alpha,k}$: fractional-chi variable;
    $v_{\alpha,k}$: its density; $m_{\alpha,k}(q)=\E[V_{\alpha,k}^q]$.
    \item $X_{\alpha,k}=Z/V_{\alpha,k}$: GSaS variable;
    $L_{\alpha,k}$: its law; $\ell_{\alpha,k}$: its density;
    $\widehat\ell_{\alpha,k}$: its characteristic function.
    \item $G_r$: unit-rate gamma variable of shape $r>0$;
    $Q_d\eqd2G_{d/2}$: chi-squared variable with $d>0$ degrees of freedom.
    \item $F_{\alpha,d,k}$: fractional F variable in \eqref{eq:frac-f}.
    \item $\zeta=\sgn(k)$ and $z$: branch parameters in \eqref{eq:z-intro};
    $\sigma_{\alpha,|k|}$: fractional-chi scale in \eqref{eq:sigma}.
    \item $U=\log V-\E[\log V]$: centered logarithmic fractional-chi.
    \item $K(s)=\log\E[V^s]$ and $C(s)=\log\E[e^{sU}]$:
    cumulant-generating functions of $\log V$ and $U$, respectively.
    \item $U_{\TM}$: the centered tempered-stable approximation to $U$.
    \item $\tauLN^2$: logarithmic variance of the lognormal limit, $U \to N(0,\tauLN^2)$, under \eqref{eq:ln-path}.
    \item $\kappa_n(Y)$: the $n$th cumulant of a random variable $Y$,
    such as $U$ or $U_{\TM}$.
    \item $\gamma_2$: excess kurtosis; $\SPD$: central density times standard
    deviation; $(v_1,v_2)$: density-moment coordinates in \eqref{eq:coordinates};
    $R=(v_1+v_2)/2$.
\end{itemize}
Auxiliary functions and parameters are defined where they are introduced.
The positive-stable index is $a\in(0,1)$; for fractional chi and GSaS,
$\alpha=2a\in(0,2)$. The endpoint $a=1$ ($\alpha=2$) is interpreted
through $S_1=T_{1,b}=1$, rather than through a density. All scales are positive. 

\section{The positive stable variable and polynomial tilting}\label{sec:tilt}

\subsection{A Mellin-transform calculus}
The positive stable random variable
$S_a$ is defined in \eqref{eq:stable-laplace}.

\begin{proposition}[Stable Mellin identity]\label{prop:stable-mellin}
For $0<a<1$ and real $q>-a$, define
\begin{equation}\label{eq:H}
  H_a(q):=\frac{\Gamma(1+q/a)}{\Gamma(1+q)}.
\end{equation}
Then
\begin{equation}\label{eq:stable-moment}
  \E[S_a^{-q}]=H_a(q),\qquad q>-a.
\end{equation}
\end{proposition}
\begin{proof}
For $q>0$, apply the gamma-integral identity
$x^{-q}=\Gamma(q)^{-1}\int_0^\infty t^{q-1}e^{-tx}\dd t$
to $x=S_a$. Taking expectations and interchanging expectation and
integration by Tonelli's theorem, then using \eqref{eq:stable-laplace}
and substituting $u=t^a$, we obtain
\[
\begin{aligned}
 \E[S_a^{-q}]
 &=\frac1{\Gamma(q)}\int_0^\infty t^{q-1}e^{-t^a}\dd t\\
 &=\frac1{a\Gamma(q)}\int_0^\infty u^{q/a-1}e^{-u}\dd u
 =\frac{\Gamma(q/a)}{a\Gamma(q)}
 =\frac{\Gamma(1+q/a)}{\Gamma(1+q)}.
\end{aligned}
\]
For $q=-u$,
$0<u<a$, use
\[
  \E[S_a^u]=\frac{u}{\Gamma(1-u)}\int_0^\infty
                  (1-e^{-t^a})t^{-u-1}\dd t
             =\frac{\Gamma(1-u/a)}{\Gamma(1-u)}.
\]
The strict convergence restriction follows from the stable upper tail.
\end{proof}

\begin{definition}\label{def:tilt}
For $b>-a$, the polynomially tilted stable variable $T_{a,b}$ has density
\begin{equation}\label{eq:tilt-density}
  f_{a,b}(s)=\frac{s^{-b}g_a(s)}{H_a(b)},\qquad s>0,
\end{equation}
where $g_a$ is the density of $S_a$, expressed in Wright-function form
in \eqref{eq:stable-wright}.
\end{definition}

To study the fractional-gamma identity \eqref{eq:main-map}, we first
derive the moments of a scaled power of $T_{a,b}$.

\begin{proposition}\label{prop:tilt-moments}

Let $Y=\sigma T_{a,b}^{-c}$, where $c\ne0$. For real $r$, the moment
$\E[Y^r]$ is finite if and only if $b+cr>-a$. In that case,
\begin{equation}\label{eq:power-moments}
  \E[Y^r]=\sigma^r\frac{H_a(b+cr)}{H_a(b)}.
\end{equation}

Furthermore, biasing the law of $Y$ by $y^r$ replaces $b$ by $b+cr$.
Successive polynomial tilts of $T_{a,b}$ add their parameters whenever
the resulting law is integrable.
\end{proposition}
\begin{proof}
Insert \eqref{eq:tilt-density} into the moment integral and apply
\eqref{eq:stable-moment}. The biased density contains
$s^{-b}(\sigma s^{-c})^r$, so the new exponent is $-(b+cr)$.
The upper tail $g_a(s)\sim a s^{-1-a}/\Gamma(1-a)$ gives necessity
of the strict inequality. Near zero the stable density decays faster
than any power.
\end{proof}

\subsection{Pitman-Yor's Chinese restaurant process}

\begin{figure}[htbp]
\centering
\includegraphics[width=\textwidth]{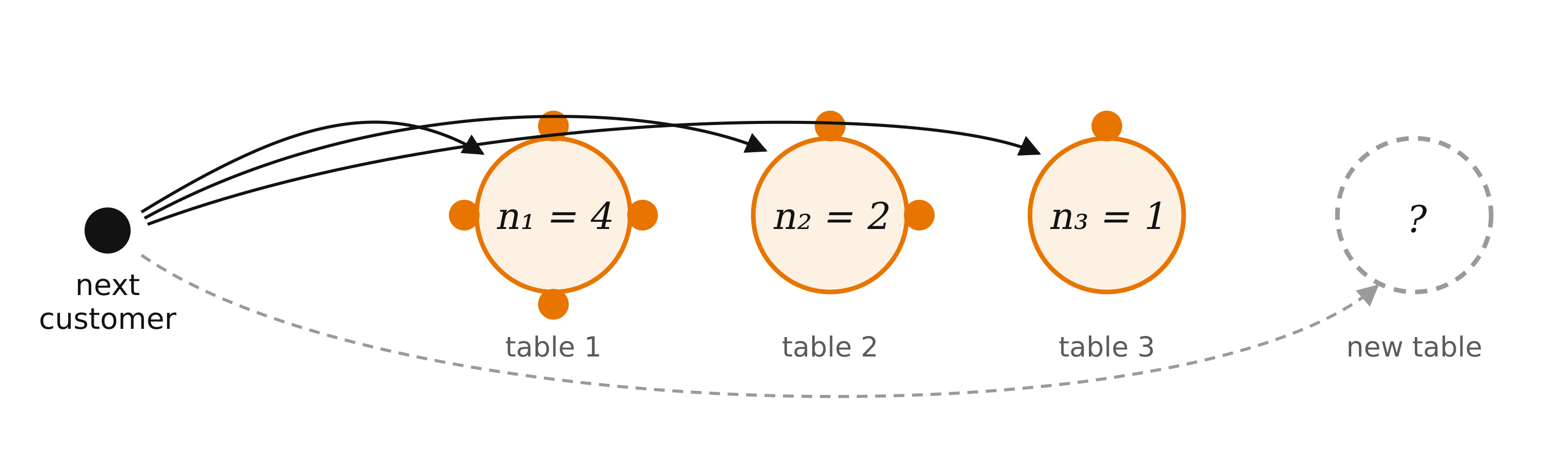}
\caption{The two-parameter Chinese restaurant process with discount $a$
and strength $b$. Seven customers occupy three tables of sizes
$(n_1,n_2,n_3)=(4,2,1)$. The next customer joins these tables with
probabilities $(4-a)/(7+b)$, $(2-a)/(7+b)$, and $(1-a)/(7+b)$,
respectively, or starts a new table with probability $(b+3a)/(7+b)$.
Solid arrows indicate existing-table choices; the dashed arrow indicates
the new-table choice.}
\label{fig:crp}
\end{figure}

The inverse power $T_{a,b}^{-a}$ has a combinatorial interpretation
through the two-parameter Chinese restaurant process (CRP). The process
starts with one customer at one table. Let $K_n$ be the number of occupied
tables after $n$ customers have been seated. With discount $a$ and strength
$b>-a$, the next customer joins a table of size $n_j$ with probability
$(n_j-a)/(n+b)$ or starts a new table with probability $(b+aK_n)/(n+b)$.
See Pitman and Yor
\cite{PitmanYor1997} and Pitman \cite{Pitman2006}. 
Figure~\ref{fig:crp} illustrates this seating rule.

The normalized table count converges to a finite, positive random
variable $D_{a,b}$, called the $\alpha$-diversity:
\begin{equation}\label{eq:diversity}
  \frac{K_n}{n^a}\longrightarrow D_{a,b}\quad\text{almost surely as }n\to\infty,
  \qquad D_{a,b}\eqd T_{a,b}^{-a}.
\end{equation}
The limit varies across independent realizations of the CRP.
Its distribution is that of the inverse power $T_{a,b}^{-a}$.

Consequently, a fractional-gamma variable is a scaled power of this
diversity variable under the parameter mapping in \eqref{eq:main-map}.

\subsection{The tilted Kanter representation}

The following representation underlies Devroye's sampler for $T_{a,b}$
and its powers \cite{Devroye2009}.
Set $\theta=(1-a)/a$ and define the Zolotarev function for $0<q<1$
\cite[p.~74]{Zolotarev1986} by
\begin{equation}\label{eq:kanter-A}
  A_a(q)=\frac{\sin(a\pi q)}{[\sin(\pi q)]^{1/a}}
                [\sin((1-a)\pi q)]^{(1-a)/a}.
\end{equation}

\begin{proposition}[Tilted Kanter representation]\label{prop:kanter}
Let $Q_{a,b}$ and $G_{1+\theta b}$ be independent, where
\begin{equation}\label{eq:angle}
  f_{Q_{a,b}}(q)=I_{a,b}A_a(q)^{-b},\qquad
  I_{a,b}=\frac{\Gamma(1+b)\Gamma(1+\theta b)}{\Gamma(1+b/a)}.
\end{equation}
Then, for $b>-a$,
\begin{equation}\label{eq:tilted-kanter}
  T_{a,b}\eqd A_a(Q_{a,b})G_{1+\theta b}^{-\theta}.
\end{equation}
At $b=0$, $Q_{a,0}$ is uniform and the gamma variable is exponential.
\end{proposition}
\begin{proof}
Kanter's identity \cite{Kanter1975} is $S_a\eqd A_a(Q)G_1^{-\theta}$ for uniform $Q$.
Bias its joint law by $S_a^{-b}=A_a(Q)^{-b}G_1^{\theta b}$.
The bias factor separates, preserving independence and changing the
gamma shape to $1+\theta b>0$. Since
$\E[S_a^{-b}]=H_a(b)$ and
$\E[G_1^{\theta b}]=\Gamma(1+\theta b)$, the angular normalizer is
$\Gamma(1+\theta b)/H_a(b)=I_{a,b}$.
\end{proof}

For numerical stability, sample $Y=\sigma T_{a,b}^{-c}$ in log space:
\begin{equation}\label{eq:log-sampling}
  \log Y=\log\sigma-c\log A_a(Q_{a,b})+c\theta \log G_{1+\theta b},
  \quad \theta= \frac{1-a}{a}.
\end{equation}

\section{Fractional gamma as a power of a tilted stable variable}\label{sec:fg}

\subsection{The Wright-function density and its probabilistic meaning}
The Wright function and its two auxiliary functions are
\begin{align}\label{eq:wright}
  W_{\lambda,\mu}(z)&=\sum_{j=0}^\infty
        \frac{z^j}{j!\Gamma(\lambda j+\mu)},\qquad\lambda>-1,\notag\\
  M_a(u)&=W_{-a,1-a}(-u),\qquad
  F_a(u)=W_{-a,0}(-u)=au \, M_a(u),\qquad u\geq0.
\end{align}
Here $M_a(u)$ is the density of $S_a^{-a}$ and
\begin{equation}\label{eq:stable-wright}
  g_a(s)=s^{-1}F_a(s^{-a}).
\end{equation}
These identities connect stable densities to the Wright-function
description; see Mainardi \cite{Mainardi2010}.

The M-Wright function $M_a$ provides a fractional extension of the
exponential kernel, with $M_0(u)=e^{-u}$ and
$M_{1/2}(u)=\pi^{-1/2}e^{-u^2/4}$. These identities yield the
generalized-gamma limit in Section~\ref{sec:fg-gg}.

\begin{definition}\label{def:fg}
For $0<a<1$, $\sigma>0$, $p\ne0$, and $d/p>-1$, define the
fractional-gamma density by
\begin{equation}\label{eq:fg-density}
  \mathfrak{N}_a(x;\sigma,d,p)=C_{a,\sigma,d,p}
       \left(\frac{x}{\sigma}\right)^{d-1} 
       F_a\left(\left(\frac{x}{\sigma}\right)^p\right),\qquad x>0,
\end{equation}
where
\begin{equation}\label{eq:fg-C}
  C_{a,\sigma,d,p}
  =\frac{|p|}{a\sigma}
       \frac{\Gamma(1+ad/p)}{\Gamma(1+d/p)}.
\end{equation}
The usual fractional-gamma family imposes $d/p\geq0$.
\end{definition}

In particular, the positive stable density in \eqref{eq:stable-wright}
is the special case $g_a(s)=\mathfrak{N}_a(s;1,0,-a)$.
Likewise, the M-Wright density satisfies
$M_a(u)=\mathfrak{N}_a(u;1,0,1)$.

\begin{theorem}[Fractional-gamma mapping]\label{thm:fg}

The density \eqref{eq:fg-density} is normalized. A random variable
$X_{\FG}\sim\mathfrak{N}_a(\sigma,d,p)$ has
the tilted stable representation

\begin{equation}\label{eq:fg-map}
  X_{\FG}\eqd\sigma T_{a,b}^{-c},\qquad
  b=\frac{ad}{p},\qquad c=\frac{a}{p}.
\end{equation}
Conversely, every $\sigma T_{a,b}^{-c}$ with $c\ne0$ and $b>-a$
has this form, with $p=a/c$ and $d=b/c$. Its real moments are
\begin{equation}\label{eq:fg-moments}
  \E[X_{\FG}^r]=\sigma^r
  \frac{\Gamma(1+(d+r)/p)}{\Gamma(1+a(d+r)/p)}
  \frac{\Gamma(1+ad/p)}{\Gamma(1+d/p)},
  \qquad\frac{d+r}{p}>-1.
\end{equation}
\end{theorem}
\begin{proof}
Let $U=T_{a,b}^{-a}$. Transforming \eqref{eq:tilt-density}, using
\eqref{eq:stable-wright}, gives
\[
  f_U(u)=\frac{u^{b/a}M_a(u)}{H_a(b)}
        =\frac{u^{b/a-1}F_a(u)}{aH_a(b)}.
\]
Now set $u=(x/\sigma)^p$ and include the absolute Jacobian
$|p|\sigma^{-1}(x/\sigma)^{p-1}$. The power of $x/\sigma$ is
$pb/a-1=d-1$, and the coefficient is \eqref{eq:fg-C}.
The parameter domain is exactly $b>-a$. The inverse parameter map
and the moment formula follow from Proposition~\ref{prop:tilt-moments}.
\end{proof}

Away from removable singularities, the normalizer and moments can
also be written
\begin{equation}\label{eq:fg-moments-unshifted}
\begin{aligned}
  C_{a,\sigma,d,p}&=\frac{|p|}{\sigma}
                   \frac{\Gamma(ad/p)}{\Gamma(d/p)},\\
  \E[X_{\FG}^r]&=\sigma^r
    \frac{\Gamma(ad/p)\Gamma((d+r)/p)}
         {\Gamma(d/p)\Gamma(a(d+r)/p)}.
\end{aligned}
\end{equation}
The shifted-gamma form \eqref{eq:fg-moments} is preferable at $d=0$
and $(d+r)/p=0$. In particular, $C=|p|/(a\sigma)$ at $d=0$.
These removable singularities are different from the genuine divergence
at $(d+r)/p=-1$.

\subsection{Classical generalized gamma}\label{sec:fg-gg}

Following the notation in the introduction, write $\GG(\sigma,d,p)$
for the generalized gamma law with density
\begin{equation}\label{eq:gg}
  f_{\GG}(x;\sigma,d,p)
  =\frac{|p|}{\sigma\Gamma(d/p)}
    \left(\frac{x}{\sigma}\right)^{d-1}
    e^{-(x/\sigma)^p},\qquad x>0,
\end{equation}
where $\sigma>0$, $p\ne0$, and $d/p>0$.

Since $M_{1/2}(u)=\pi^{-1/2}e^{-u^2/4}$, one obtains the exact
specialization
\begin{equation}\label{eq:fg-gg-half}
  \mathfrak{N}_{1/2}(\sigma,d,p)
       =\GG(2^{1/p}\sigma,d+p,2p).
\end{equation}
The shifts $d\mapsto d+p$ and $p\mapsto2p$ are essential; ordinary
generalized gamma is not obtained by leaving every parameter unchanged.

In Section~\ref{sec:fcm}, we use this specialization to recover the
normalized classical chi distribution from fractional chi.

For fixed $\sigma>0$, $p\ne0$, and $d/p>-1$, the fractional-gamma law
converges to a generalized gamma law:
\begin{equation}\label{eq:fg-gg-zero}
  \mathfrak{N}_a(\sigma,d,p)\tod\GG(\sigma,d+p,p),
  \qquad a\downarrow0.
\end{equation}
For $r$ in a neighborhood of zero, the moments in \eqref{eq:fg-moments}
converge to
\[
  \sigma^r\frac{\Gamma(1+(d+r)/p)}{\Gamma(1+d/p)},
\]
the moments of $\GG(\sigma,d+p,p)$. On both sides, the Mellin
moments are moment-generating functions of the corresponding
logarithms. Convergence near zero therefore gives the stated limit.

At the other endpoint, $a\uparrow1$, the variable
$X_{\FG}\tod\sigma$ with the other parameters fixed.

\section{Fractional chi, biasing, and reflection}\label{sec:fcm}

\subsection{Two branches of fractional chi}

We write $V_{\alpha,k}\sim\bar\chi_{\alpha,k}$ for a fractional-chi
random variable and $v_{\alpha,k}$ for its density when $0<\alpha<2$.
For $0<\alpha\leq2$, the ordinary branch has $k>\max(0,1-\alpha)$
and the characteristic branch has $k<0$. For $0<\alpha<2$, the
GSaS laws with admissible $0<k<1$ have infinite fourth moments and lie
outside the finite-kurtosis shape analysis.

For $0<\alpha<2$, these branches are defined in terms of the
fractional-gamma family by
\begin{align}\label{eq:fcm-definition}
  V_{\alpha,k}&\sim
       \mathfrak{N}_{\alpha/2}(\sigma_{\alpha,k},k-1,\alpha),&& k>\max(0,1-\alpha),\notag\\
  V_{\alpha,-r}&\sim
       \mathfrak{N}_{\alpha/2}(\sigma_{\alpha,r}^{-1},-r,-\alpha),&&r>0.
\end{align}
The overbar in $\bar\chi_{\alpha,k}$ indicates the scale normalization
adopted in \cite{LihnBook}, where the family is called
\emph{fractional-chi-mean} (FCM):
\begin{equation}\label{eq:sigma}
  \sigma_{\alpha,r}=\frac{r^{1/2-1/\alpha}}{\sqrt2},\qquad r>0.
\end{equation}
In the classical case $\alpha=1$, the ordinary branch is
$V_{1,k}\eqd\chi_k/\sqrt{k}$, the root mean square of $k$ independent
standard normal variables when $k$ is an integer. Thus the normalization
gives $\E[V_{1,k}^2]=1$ for all $k>0$; see
Section~\ref{sec:classic-chi-mean}.

This scale normalization gives GSaS the standard symmetric $\alpha$-stable law
at $k=1$, the exponential-power law at $k=-1$, and Student's $t_k$ law
at $\alpha=1$ on the ordinary branch. For fixed $\alpha$, GSaS approaches
a Gaussian law on either branch as $|k|\to\infty$, with a scale depending
on $\alpha$ and the branch.

Other scale conventions may be useful for different purposes. For example,
the lognormal limit in Section~\ref{sec:limits} uses geometric centering,
$V'=V_{\alpha,k}/\exp(\E[\log V_{\alpha,k}])$, so that $\E[\log V']=0$.

\begin{theorem}[Unified fractional-chi representation]\label{thm:fcm}
The two branches admit a unified tilted-stable representation. Set
$\zeta=\sgn(k)$ as the branch indicator, and
\begin{equation}\label{eq:z}
  z=\begin{cases}k-1,&k>\max(0,1-\alpha),\\ |k|,&k<0.\end{cases}
\end{equation}
With $\sigma=\sigma_{\alpha,|k|}$,
\begin{equation}\label{eq:fcm-map}
  V_{\alpha,k}\eqd\sigma^\zeta
                   T_{\alpha/2,z/2}^{-\zeta/2}.
\end{equation}
At $\alpha=2$, take $T_{1,b}=1$, so $V_{2,k}=\sigma^\zeta$ and
$m_{2,k}(q)=\sigma^{\zeta q}$ for all real $q$.
For $0<\alpha<2$, its moment function is
\begin{equation}\label{eq:fcm-moments}
  m_{\alpha,k}(q):=\E[V_{\alpha,k}^{q}]
  =\sigma^{\zeta q}
       \frac{H_{\alpha/2}((z+\zeta q)/2)}{H_{\alpha/2}(z/2)},
  \qquad z+\zeta q>-\alpha.
\end{equation}
\end{theorem}
\begin{proof}
For $0<\alpha<2$, apply Theorem~\ref{thm:fg} on each branch. The positive-branch tilt
is $(\alpha/2)(k-1)/\alpha=(k-1)/2$, while the negative-branch tilt
is $(\alpha/2)(-r)/(-\alpha)=r/2$. Their power parameters are
$1/2$ and $-1/2$, respectively. Proposition~\ref{prop:tilt-moments}
gives \eqref{eq:fcm-moments} and its strict domain.
\end{proof}

We focus on GSaS distributions with finite fourth moments
(Section~\ref{sec:moment}). For $0<\alpha<2$, this requires
$k>5-\alpha$ on the ordinary branch; all fourth moments exist on the
characteristic branch.

For $z>0$, an alternative form of \eqref{eq:fcm-moments} is
\begin{equation}\label{eq:fcm-unshifted}
  m_{\alpha,k}(q)=\sigma^{\zeta q}
   \frac{\Gamma((z+\zeta q)/\alpha)}{\Gamma(z/\alpha)}
   \frac{\Gamma(z/2)}{\Gamma((z+\zeta q)/2)}.
\end{equation}
For $z\leq0$, use the $H$-form. A finite analytic continuation beyond
$z+\zeta q>-\alpha$ does not restore a divergent moment.

\subsection{The characteristic branch and reflection}
The characteristic branch extends fractional chi to negative degrees of
freedom. For $r>0$, its tilted-stable representation is
\begin{equation}\label{eq:characteristic-fcm}
  V_{\alpha,-r}\eqd
  \sigma_{\alpha,r}^{-1}T_{\alpha/2,r/2}^{1/2}.
\end{equation}
Its name comes from the characteristic-function transform of a Gaussian
mixture. For $r\geq1$, the normalized characteristic function of the
ordinary-branch ratio $Z/V_{\alpha,r}$ is the density of the
characteristic-branch ratio $Z/V_{\alpha,-r}$. The precise duality is
given in \eqref{eq:dual}. 

At $r=1$, it connects the symmetric stable law
to the exponential-power law. Thus the two branches extend this familiar
density--characteristic-function correspondence to the fractional
family; see Chapters~7 and~9 of \cite{LihnBook}.

The following reflection formula constructs the characteristic branch
from the ordinary branch by size biasing followed by reciprocation.

\begin{proposition}[Reflection by size biasing and reciprocation]\label{prop:reflection}
Let $r\geq1$, and let $V_{\alpha,r}^{*}$ be the size-biased version of
$V_{\alpha,r}$, with density $u \,v_{\alpha,r}(u)/m_{\alpha,r}(1)$.
Then
\begin{align}\label{eq:reflection}
  V_{\alpha,-r}&\eqd\frac1{V_{\alpha,r}^{*}},\notag\\
  v_{\alpha,-r}(v)&=
       \frac{v^{-3}v_{\alpha,r}(1/v)}{m_{\alpha,r}(1)},\notag\\
  m_{\alpha,-r}(q)&=
       \frac{m_{\alpha,r}(1-q)}{m_{\alpha,r}(1)}.
\end{align}
The moment identity holds wherever its numerator is finite.
\end{proposition}
\begin{proof}
Biasing $V_{\alpha,r}=\sigma T_{\alpha/2,(r-1)/2}^{-1/2}$
by its first power raises the stable tilt by $1/2$, by
Proposition~\ref{prop:tilt-moments}. Taking the reciprocal gives
$\sigma^{-1}T_{\alpha/2,r/2}^{1/2}$, the required negative branch.
The density and moment identities follow by the reciprocal Jacobian.
\end{proof}

The reciprocal $1/V_{\alpha,r}$ retains the ordinary tilt $(r-1)/2$.
The size bias in \eqref{eq:reflection} gives the characteristic branch
its tilt $r/2$. Proposition~\ref{prop:dual} shows that the resulting
GSaS density is the normalized ordinary-branch characteristic function
from \eqref{eq:gsas-cf}.

\subsection{The classical chi-mean case}\label{sec:classic-chi-mean}
The positive $1/2$-stable density gives
\begin{equation}\label{eq:half-gamma}
  T_{1/2,b}\eqd\frac1{4G_{b+1/2}},\qquad b>-1/2.
\end{equation}
Consequently,
\begin{equation}\label{eq:classic-chi}
  V_{1,k}\eqd\sqrt{Q_k/k},\quad k>0;
  \qquad V_{1,-r}\eqd\sqrt{r/Q_{r+1}},\quad r>0.
\end{equation}
Thus the positive branch agrees with classical chi divided by $\sqrt k$.
The shift to $r+1$ in the second formula is another way to see the
effect of size biasing.

\section{GSaS and fractional F distributions}\label{sec:gsas}

\subsection{A Gaussian numerator: the GSaS family}
\begin{definition}\label{def:gsas}
The generalized symmetric alpha-stable variable, abbreviated GSaS, is
\begin{equation}\label{eq:gsas}
  X_{\alpha,k}:=\frac{Z}{V_{\alpha,k}}
   \eqd\sigma^{-\zeta}Z T_{\alpha/2,z/2}^{\zeta/2}.
\end{equation}
Here $\sigma=\sigma_{\alpha,|k|}$ is defined in \eqref{eq:sigma}.
Its law is denoted by $L_{\alpha,k}$ in \cite{LihnBook}.
\end{definition}

We denote the density of $X_{\alpha,k}$ by $\ell_{\alpha,k}$.
Conditional on $V_{\alpha,k}=v$, the variable $X_{\alpha,k}$ has a
centered normal distribution with variance $v^{-2}$ and density
$v\phi(xv)$, where $\phi$ is the standard normal density. 
Averaging over $V_{\alpha,k}$ gives
\begin{equation}\label{eq:gsas-kernels}
  \ell_{\alpha,k}(x)=\int_0^\infty
          v\phi(xv)v_{\alpha,k}(v)\dd v.
\end{equation}
This density is normalized by Tonelli's theorem.

The hat denotes the characteristic function, or Fourier transform of the
density. Averaging the conditional normal characteristic function gives
\begin{equation}\label{eq:gsas-cf}
\begin{aligned}
  \widehat\ell_{\alpha,k}(t)
    &:=\E[e^{itX_{\alpha,k}}]\\
    &=\E\!\left[e^{-t^2/(2V_{\alpha,k}^2)}\right].
\end{aligned}
\end{equation}

\begin{proposition}[Density--characteristic-function duality]\label{prop:dual}
For $r\geq1$,
\begin{equation}\label{eq:dual}
  \ell_{\alpha,-r}(x)=
       \frac{\widehat\ell_{\alpha,r}(x)}
            {\sqrt{2\pi}m_{\alpha,r}(1)}
       =\frac{\widehat\ell_{\alpha,r}(x)}{2\pi\ell_{\alpha,r}(0)}.
\end{equation}
\end{proposition}
\begin{proof}
Substitute \eqref{eq:reflection} into \eqref{eq:gsas-kernels} and
change variables $v=1/u$. The result is
$\E[\phi(x/V_{\alpha,r})]/m_{\alpha,r}(1)$, which is the
stated characteristic function divided by its normalizer.
\end{proof}
This duality explains the name characteristic branch and its connection
to the exponential-power family.

\begin{proposition}[Moments and special cases]\label{prop:gsas}
For $q>-1$,
\begin{equation}\label{eq:gsas-moments}
  \E[|X_{\alpha,k}|^q]
   =\frac{2^{q/2}\Gamma((q+1)/2)}{\sqrt\pi}
      m_{\alpha,k}(-q)
\end{equation}
whenever $z-\zeta q>-\alpha$ for $0<\alpha<2$, and for all $q>-1$
at $\alpha=2$. In particular,
\begin{align}\label{eq:gsas-special}
  \E[e^{itX_{\alpha,1}}]&=e^{-|t|^\alpha},\notag\\
  \ell_{\alpha,-1}(x)&=
       \frac{\alpha}{2\Gamma(1/\alpha)}e^{-|x|^\alpha},\notag\\
  X_{1,k}&\eqd t_k,\qquad k>0.
\end{align}
\end{proposition}
\begin{proof}
The absolute normal moment and independence prove
\eqref{eq:gsas-moments}. At $k=1$, $V=2^{-1/2}S_{\alpha/2}^{-1/2}$;
the characteristic function in \eqref{eq:gsas-cf} becomes
$\E[e^{-t^2S_{\alpha/2}}]=e^{-|t|^\alpha}$.
The exponential-power identity follows by setting $r=1$ in
\eqref{eq:dual} and using
$\sqrt{2\pi}m_{\alpha,1}(1)=2\Gamma(1/\alpha)/\alpha$.
The Student identity follows from \eqref{eq:classic-chi}.
\end{proof}

The first two identities in \eqref{eq:gsas-special} share the kernel
$e^{-|x|^\alpha}$. It comes from the positive stable Laplace transform
\eqref{eq:stable-laplace} with $a=\alpha/2$ evaluated at $t=x^2$.
This kernel is the symmetric stable characteristic function and,
after normalization, the exponential-power density.

\subsection{Moment domains, central peak, and tail order}\label{sec:moment}
For $0<\alpha<2$ and $k>\max(0,1-\alpha)$, the $q$th absolute moment, $q\geq0$,
exists precisely when
\begin{equation}\label{eq:gsas-domain}
  q<k+\alpha-1.
\end{equation}
In particular, variance requires $k>3-\alpha$, and the fourth moment
requires $k>5-\alpha$. On the negative branch all nonnegative
moments exist. A finite central density there additionally requires
$|k|>1-\alpha$, since it uses $m_{\alpha,k}(1)$.

These conditions can also be read directly from the density. Since
$F_a(u)\sim au/\Gamma(1-a)$ as $u\downarrow0$, the ordinary-branch
mixing density satisfies
\[
  v_{\alpha,k}(v)\sim C_0v^{k+\alpha-2},\qquad v\downarrow0,
\]
with $C_0>0$. Substituting this small-$v$ asymptotic into
\eqref{eq:gsas-kernels} yields the following power-law decay for the
GSaS density.
\begin{equation}\label{eq:tail-order}
  \ell_{\alpha,k}(x)\sim C_0|x|^{-(k+\alpha)}
     \int_0^\infty u^{k+\alpha-1}\phi(u)\dd u,
     \qquad |x|\longrightarrow\infty.
\end{equation}
The asymptotic follows by rescaling $u=|x|v$; the part bounded away
from $v=0$ is exponentially small. The power recovers $1+\alpha$
for stable densities and $1+k$ for Student densities.

Whenever the required moments exist, symmetry gives
\begin{equation}\label{eq:gsas-shape}
  \Var(X)=m(-2),\qquad
  \gamma_2=3\frac{m(-4)}{m(-2)^2}-3,\qquad
  \SPD=\frac{m(1)\sqrt{m(-2)}}{\sqrt{2\pi}},
\end{equation}
where $m=m_{\alpha,k}$ and $\gamma_2$ is excess kurtosis.
$\SPD$ is the density at the center multiplied by the standard
deviation, so it is invariant under location and scale. The center is
a mode, since each conditional normal density is maximized there.
These quantities describe distributional shape rather than a choice
of return units.
Section~\ref{sec:limits} uses $\gamma_2$ and $\SPD$
to define the density-moment coordinates.

\subsection{The fractional F law}

For a positive integer $d$, let $Z_d$ be either a standard $d$-dimensional multivariate
normal vector or a multivariate skew-normal vector with zero location
and identity dispersion. In both cases, its squared norm is
chi-squared, independently of the skewness parameter:

\begin{equation}\label{eq:normal-squared-norm}
  Q_d:=\lVert Z_d\rVert^2
      =Z_d^{\mathsf T}Z_d
      =\sum_{j=1}^d Z_{d,j}^2\sim\chi_d^2.
\end{equation}
The skew-normal selective-sampling construction preserves this
norm~\cite[Chapter~5]{Azzalini2013}.
For a full explanation, including the general quadratic form,
see Chapters~8, 14, and~15 of \cite{LihnBook}.

\begin{definition}[Fractional F distribution]\label{def:frac-f}
For $d>0$, let $Q_d\sim\chi_d^2$ be independent of the fractional-chi
variable $V_{\alpha,k}$. The fractional F variable is
\begin{equation}\label{eq:frac-f}
\begin{aligned}
  F_{\alpha,d,k}&:=\frac{Q_d}{dV_{\alpha,k}^2}\\
  &\eqd\frac{2}{d}\,
       \sigma_{\alpha,|k|}^{-2\zeta}\,
       G_{d/2}\,T_{\alpha/2,z/2}^{\zeta}.
\end{aligned}
\end{equation}
Here $\zeta=\sgn(k)$ and $z$ is given by \eqref{eq:z};
$G_{d/2}$ and $T_{\alpha/2,z/2}$ are independent.
\end{definition}

On the ordinary branch at $\alpha=1$, \eqref{eq:classic-chi} gives
$kV_{1,k}^2\sim\chi_k^2$, so \eqref{eq:frac-f} reduces to the classical
$F_{d,k}$ law. For $d=1$, the GSaS numerator $Z$ in \eqref{eq:gsas}
satisfies $Z^2\sim\chi_1^2$ and is independent of $V_{\alpha,k}$.
Taking $Q_1=Z^2$ in \eqref{eq:frac-f} therefore gives
\begin{equation}\label{eq:gsas-square}
  X_{\alpha,k}^2\eqd F_{\alpha,1,k}.
\end{equation}

\begin{theorem}[Fractional F density and moments]\label{thm:frac-f}
The variable $F_{\alpha,d,k}$ has density, for $x>0$,
\begin{equation}\label{eq:frac-f-density}
  f_{\alpha,d,k}^{F}(x)=
  \frac{(d/2)^{d/2}x^{d/2-1}}{\Gamma(d/2)}
  \E\!\left[V_{\alpha,k}^{d}
           e^{-dxV_{\alpha,k}^2/2}\right].
\end{equation}
Its moments are
\begin{equation}\label{eq:frac-f-moments}
  \E[(F_{\alpha,d,k})^q]=
   (2/d)^q\frac{\Gamma(d/2+q)}{\Gamma(d/2)}m_{\alpha,k}(-2q),
\end{equation}
whenever $q>-d/2$ and $z-2\zeta q>-\alpha$.
\end{theorem}
\begin{proof}
Conditional on $V_{\alpha,k}=v$, the variable $F_{\alpha,d,k}$ is
$Q_d/(dv^2)$. The change of variables $q=dv^2x$ has Jacobian $dv^2$,
so its conditional density is
\[
 f_{F\mid V}(x\mid v)
 =dv^2\frac{(dv^2x)^{d/2-1}e^{-dv^2x/2}}{2^{d/2}\Gamma(d/2)},
 \qquad x>0.
\]
Collecting the powers of $v$ and averaging over $V_{\alpha,k}$ gives
\eqref{eq:frac-f-density}. Independence also gives
$\E[F_{\alpha,d,k}^q]=d^{-q}\E[Q_d^q]m_{\alpha,k}(-2q)$.
Substituting the chi-squared moment yields \eqref{eq:frac-f-moments}
and its stated domain.
\end{proof}

\section{L\'evy measure, lognormal-normal and tempered-stable limits}\label{sec:limits}

\subsection{Gaussian limits and their scales}

The fractional-chi normalization $\sigma_{\alpha,|k|}$ in \eqref{eq:sigma}
recovers the symmetric stable, Student's $t$, and exponential-power
special cases of GSaS in their standard forms. As $|k|\to\infty$ at fixed
$\alpha$, the Gaussian limit scale depends only on $\alpha$ and the
branch. The proposition below also gives the scale as $\alpha\uparrow2$
at fixed $k$.

\begin{proposition}\label{prop:normal-limits}
Fix $0<\alpha<2$. As $r\to\infty$,
\begin{equation}\label{eq:fixed-alpha}
  V_{\alpha,r}\longrightarrow\alpha^{-1/\alpha},\qquad
  V_{\alpha,-r}\longrightarrow\alpha^{1/\alpha}
  \quad\text{in probability}.
\end{equation}
Consequently,
\begin{equation}\label{eq:normal-limits}
  X_{\alpha,r}\tod\alpha^{1/\alpha}Z,\qquad
  X_{\alpha,-r}\tod\alpha^{-1/\alpha}Z.
\end{equation}
At fixed admissible $k$, the limit $\alpha\uparrow2$ instead gives
\begin{equation}\label{eq:alpha-two}
  X_{\alpha,k}\tod
  \begin{cases}\sqrt2\,Z,&k>0,\\ Z/\sqrt2,&k<0.\end{cases}
\end{equation}

Dividing by the corresponding limiting scale gives a standard normal
limit. Dividing by the standard deviation of the GSaS variable gives
the same limit along both large-$r$ paths and along the
$\alpha\uparrow2$ path for fixed $k>1$ or $k<0$.
\end{proposition}
\begin{proof}
For fixed $\alpha$, apply the gamma-ratio asymptotic
$\Gamma(x+h)/\Gamma(x)\sim x^h$ to \eqref{eq:fcm-unshifted} for
$q=1,2$. The means of $V_{\alpha,r}$ and $V_{\alpha,-r}$ converge to
$\alpha^{-1/\alpha}$ and $\alpha^{1/\alpha}$, respectively, and their
second moments converge to the squares of those limits. Chebyshev's
inequality gives \eqref{eq:fixed-alpha}, and Slutsky's theorem gives
\eqref{eq:normal-limits}.

At fixed $k$, as $\alpha\uparrow2$, the $H_{\alpha/2}$ factors in
\eqref{eq:fcm-moments} tend to one for $q=1,2$. Since
$\sigma_{\alpha,|k|}\to1/\sqrt2$, the mean tends to $2^{-\zeta/2}$
and the variance tends to zero. Applying Slutsky's theorem to
$X_{\alpha,k}=Z/V_{\alpha,k}$ gives \eqref{eq:alpha-two}.

For standard-deviation normalization, the variance of $X_{\alpha,k}$
is $m_{\alpha,k}(-2)$ whenever this moment is finite. The same moment
formulas at $q=-2$ show that this variance converges to the square of
the corresponding Gaussian scale along both large-$r$ paths and
along $\alpha\uparrow2$ for fixed $k>1$ or $k<0$. Slutsky's theorem
then gives the standard normal limit.
\end{proof}

At $k=1$, the stable law has infinite variance for every $\alpha<2$.
Division by the limiting scale $\sqrt2$ therefore gives the standard
normal limit along this path.

The Gaussian limits above hold with either $\alpha$ or $k$ fixed.
For the lognormal limit below, we let $|k|\to\infty$ and $\alpha\downarrow0$
jointly, with the ratio $\delta/z$ in \eqref{eq:ln-path} tending to a
finite positive constant. Subtracting the mean of $\log V$ cancels the
additive scale term $\zeta\log\sigma_{\alpha,|k|}$.
The centered law and its lognormal limit after exponentiation are
therefore independent of the choice of $\sigma_{\alpha,|k|}$.

\subsection{The logarithm of fractional chi and its L\'evy measure}

Consider the case $z>0$, which corresponds to $k>1$ or $k<0$
by \eqref{eq:z-intro}. Set
\[
  \epsilon=1/\alpha,\qquad g=1/2,\qquad \delta=\epsilon-g>0.
\]
Define the log-gamma difference
\begin{equation}\label{eq:log-gamma-difference}
  \Delta_\alpha(x):=\log\Gamma(\epsilon x)-\log\Gamma(gx),
  \qquad \operatorname{Re}x>0.
\end{equation}
Equation~\eqref{eq:fcm-unshifted} gives the log-Mellin transform
\begin{equation}\label{eq:log-Mellin}
  K(s):=\log\E[V^s]
   =\zeta s\log\sigma+\Delta_\alpha(z+\zeta s)-\Delta_\alpha(z),
  \qquad z+\zeta\operatorname{Re}s>0.
\end{equation}
The stated domain suffices for this representation; the full real
moment domain is $z+\zeta s>-\alpha$.
For real $s$ near zero, $V^s=e^{s\log V}$, hence
$K(s)=\log\E[e^{s\log V}]$ is the cumulant-generating function of
$\log V$. Equation~\eqref{eq:log-Mellin} follows by taking logarithms
of the moment formula \eqref{eq:fcm-unshifted}.

Its derivatives at zero
give $\mu_V=K'(0)$ and $\kappa_n(\log V)=K^{(n)}(0)$.
The log-mean and the higher logarithmic cumulants are
\begin{align}\label{eq:log-cumulants}
  \mu_V:=\E[\log V]&=\zeta\log\sigma+
               \zeta[\epsilon\psi(\epsilon z)-g\psi(gz)],\notag\\
  \kappa_n(\log V)&=\zeta^n
    [\epsilon^n\psi^{(n-1)}(\epsilon z)
                    -g^n\psi^{(n-1)}(gz)],\qquad n\geq2.
\end{align}

\begin{lemma}[Exact logarithmic L\'evy representation]\label{lem:levy}
For $U=\log V-\mu_V$, its cumulant-generating function is
$C(s) :=\log\E[e^{sU}] = K(s) - s \mu_V$.

Define the Bernoulli function in this context\footnote{
The name refers to its Laurent expansion in Bernoulli numbers,
defined by $t/(e^t-1)=\sum_{n=0}^{\infty}B_n t^n/n!$:
\[
 B_\epsilon(r)=\frac{\epsilon-g}{r}
 +\sum_{n=1}^{\infty}\frac{B_{2n}}{(2n)!}
   \bigl(\epsilon^{1-2n}-g^{1-2n}\bigr)r^{2n-1}.
\]
For $\epsilon,g>0$, the series converges for
$0<|r|<2\pi\min(\epsilon,g)$; see
\href{https://dlmf.nist.gov/24.2}{DLMF, \S24.2}.
}
\begin{equation}\label{eq:B}
  B_\epsilon(r)=\frac1{1-e^{-r/\epsilon}}-
                     \frac1{1-e^{-r/g}},\qquad r>0.
\end{equation}
Then
\begin{equation}\label{eq:log-levy}
  C(s) =\int_0^\infty(e^{-\zeta sr}-1+\zeta sr)
                        \frac{e^{-zr}B_\epsilon(r)}r\dd r.
\end{equation}
The integral converges for $z+\zeta\operatorname{Re}s>0$.

Its L\'evy measure has jump direction $-\zeta$ and jump-magnitude measure
\begin{equation}\label{eq:levy-measure}
  \rho(\dd r)=\frac{e^{-zr}B_\epsilon(r)}r\dd r,\qquad r>0.
\end{equation}
The variable $U$ is infinitely divisible with no Gaussian component.

\end{lemma}
\begin{proof}
Since $e^{sU}=e^{-s\mu_V}V^s$ and $\mu_V=K'(0)$, centering gives
\[
\begin{aligned}
 C(s)&=\log\!\left(e^{-s\mu_V}\E[V^s]\right)=K(s)-s\mu_V\\
     &=\Delta_\alpha(z+\zeta s)-\Delta_\alpha(z)
       -\zeta s\Delta_\alpha'(z).
\end{aligned}
\]
The polygamma integral, after a change of variable in each term,
gives
\[
  \Delta_\alpha''(x)=\int_0^\infty r e^{-xr}B_\epsilon(r)\dd r.
\]
Integrate twice between $z$ and $z+\zeta s$, subtracting the
linear term, to obtain \eqref{eq:log-levy}. Since $\epsilon>g$,
$B_\epsilon>0$. Near zero it equals $\delta/r+O(r)$, and at
infinity it decays exponentially. Thus
$\int(1\wedge r^2)\rho(\dd r)<\infty$; the compensation in
\eqref{eq:log-levy} ensures convergence and mean zero. This is
a L\'evy--Khintchine representation with no quadratic Gaussian term.
\end{proof}

Infinite divisibility embeds $\log V$ as the time-one law of an additive
L\'evy process $(L_t)_{t\geq0}$. Its exponential $V_t=e^{L_t}$ is a
positive process with stationary independent multiplicative increments
and $V_1\eqd V$. A logarithmic jump $-\zeta r$ multiplies $V_t$ by
$e^{-\zeta r}$: the ordinary branch has downward multiplicative jumps,
and the characteristic branch upward multiplicative jumps.

The following bound controls both the Gaussian limit in log space
and the tempered-stable approximation:
\begin{equation}\label{eq:kernel-bound}
  B_\epsilon(r)=\frac\delta r-q_\epsilon(r),\qquad
  0\leq q_\epsilon(r)\leq\frac{\delta r}{6\epsilon},\qquad r>0.
\end{equation}
Indeed, if
$b(u)=(1-e^{-u})^{-1}-u^{-1}-1/2$, then
$q_\epsilon(r)=b(r/g)-b(r/\epsilon)$.
The elementary inequalities $0\leq b'(u)\leq1/12$ give
\eqref{eq:kernel-bound}, since $g=1/2$. The lower bound follows
from $\sinh(u/2)\geq u/2$, and the upper bound follows from the
partial-fraction expansion of $\coth(u/2)$.

\begin{theorem}[Lognormal and lognormal-normal boundary]\label{thm:lnn}
On either fixed-sign branch let $z\to\infty$ and
\begin{equation}\label{eq:ln-path}
  \frac\delta z=\frac{1/\alpha-1/2}{z}\longrightarrow\tauLN^2,
  \qquad 0<\tauLN^2<\infty.
\end{equation}
Then the centered logarithm has a Gaussian limit, and the
geometrically centered fractional-chi variable has a lognormal limit:
\begin{equation}\label{eq:ln-limit}
  U\tod N(0,\tauLN^2),\qquad
  V':=e^{\log V-\E\log V}\tod\LN(0,\tauLN^2).
\end{equation}
Consequently, for independent standard normals $Z,W$, with $Z$
independent of $V$, write $X_{\LNN}:=Ze^{\tauLN W}$. The rescaled GSaS
variable satisfies
\begin{equation}\label{eq:lnn-limit}
  X':=e^{\E\log V}X_{\alpha,k}
      =\frac Z{V'}\tod X_{\LNN}\sim\operatorname{LNN}(\tauLN^2).
\end{equation}
For every fixed real $q$, the moments converge as well:
$\E[(V')^q]\to\exp(q^2\tauLN^2/2)$.
\end{theorem}

\begin{proof}
Because $U$ is centered, $C(0)=C'(0)=0$. Expanding around zero gives
$C(s) =\frac{1}{2} s^2 \Var(U)+R_z(s)$ where
\begin{align*}
  R_z(s)&:=\int_0^\infty
    \left(e^{-\zeta sr}-1+\zeta sr-\frac{s^2r^2}{2}\right)
    \frac{e^{-zr}B_\epsilon(r)}{r}\dd r.
\end{align*}

We show that $\Var(U)\to\tauLN^2$ and $R_z(s)\to0$ separately.
By \eqref{eq:kernel-bound},
\[
  0\leq\frac\delta z-\kappa_2(U)
       \leq\frac\delta{3\epsilon z^3}.
\]
The right side tends to zero. In the centered exponent
\eqref{eq:log-levy}, the remainder after the quadratic term,
uniformly for $|s|\leq M<z$, has absolute value at most
\[
  \frac{|s|^3}{6}\int_0^\infty
           r^2 e^{-(z-M)r}B_\epsilon(r)\dd r
       \leq\frac{\delta |s|^3}{6(z-M)^2}.
\]
On path \eqref{eq:ln-path} this is $O_M(z^{-1})$. Hence
$C(s)\to\tauLN^2s^2/2$ locally uniformly, proving convergence in law.
For each fixed real $q$, the condition $z+\zeta q>0$ holds eventually,
and $V'=e^U$ gives
\[
 \E[(V')^q]=\E[e^{qU}]=e^{C(q)}\longrightarrow e^{q^2\tauLN^2/2}.
\]
Exponentiation proves the lognormal assertion. Independence and the continuous
mapping theorem give $Z/V'\tod Ze^{-\tauLN W}$, which has the same
law as $X_{\LNN}$.
\end{proof}

The joint limit forces $\alpha\downarrow0$ and is equivalently
$\alpha|k|\to1/\tauLN^2$. It differs from the fixed-$\alpha$
large-$|k|$ limit in Proposition~\ref{prop:normal-limits}.
The rescaling is essential: the original $\E\log V$ generally
diverges along \eqref{eq:ln-path}. The lognormal is in the closure
of the geometrically centered family, rather than being an exact
finite-parameter fractional-chi member.

\subsection{A compensated tempered-stable approximation of index one}

Near the lognormal boundary, the centered logarithm $U$ admits a
centered classical tempered-stable approximation $U_{\TM}$ of index one.
Exponential tempering suppresses large jumps in the stable L\'evy
measure; see Rosi\'nski \cite{Rosinski2007} and Massing
\cite{Massing2024}. For related financial applications, see
Carr et al.\ \cite{Carr2007}.

The following theorem derives this approximation from the exact
L\'evy measure of $U$ and quantifies its cumulant error.

\begin{theorem}\label{thm:cts}
Fix $\tauLN^2>0$ and use the exact path $\delta=\tauLN^2z$.
Let $U_{\TM}$ be centered and infinitely divisible, with no Gaussian component and
jump-magnitude measure
\begin{equation}\label{eq:cts-measure}
  \rho_{\TM}(\dd r)=
       \tauLN^2z\,\frac{e^{-zr}}{r^2}\dd r,\qquad r>0,
\end{equation}
and jump direction $-\zeta$. 
Its cumulant-generating function is
\begin{equation}\label{eq:cts-cgf}
  C_{\TM}(s)=\tauLN^2z^2
       \left[(1+\zeta s/z)\log(1+\zeta s/z)-\zeta s/z\right],
       \qquad z+\zeta\operatorname{Re}s>0.
\end{equation}
For every fixed integer $n\geq2$,
\begin{align}\label{eq:cts-cumulants}
  \kappa_n(U_{\TM})&=(n-2)! \, \tauLN^2
                                  (-\zeta/z)^{n-2},\notag\\
  \kappa_n(U)&= \kappa_n(U_{\TM}) \, (1-R_n),
\end{align}
where 
\begin{align*}
  0\leq R_n&\leq\frac{n(n-1)}{6\epsilon z^2}
                \leq\frac{n(n-1)}{6\tauLN^2z^3}.
\end{align*}
Moreover, $C(s)-C_{\TM}(s)=O_M(z^{-3})$ uniformly on
$|s|\leq M$ for each fixed $M$.
\end{theorem}
\begin{proof}
Replacing $B_\epsilon(r)$ in \eqref{eq:log-levy} by $\delta/r$
gives \eqref{eq:cts-measure}, since $\delta=\tauLN^2z$.
For jumps $-\zeta r$, the centered L\'evy--Khintchine formula yields
\[
 C_{\TM}(s)=\tauLN^2z\int_0^\infty
       \frac{e^{-\zeta sr}-1+\zeta sr}{r^2}e^{-zr}\dd r.
\]
The linear compensation makes the integrand bounded near zero and
ensures $C_{\TM}(0)=C'_{\TM}(0)=0$. For
$z+\zeta\operatorname{Re}s>0$, differentiation under the integral gives
\[
\begin{aligned}
 C''_{\TM}(s)&=\tauLN^2z\int_0^\infty e^{-(z+\zeta s)r}\dd r
             =\frac{\tauLN^2z}{z+\zeta s},\\
 C'_{\TM}(s)&=\zeta\tauLN^2z\log(1+\zeta s/z).
\end{aligned}
\]
Integrating once more from $0$ to $s$ gives \eqref{eq:cts-cgf},
with the principal logarithm. Differentiation at $s=0$ then gives
the cumulants $\kappa_n(U_{\TM})$ in \eqref{eq:cts-cumulants}.

For the exact cumulants use
\[
  \kappa_n(U)=(-\zeta)^n\int_0^\infty
                   r^{n-1}e^{-zr}B_\epsilon(r)\dd r.
\]
The leading integral is $\delta\Gamma(n-1)/z^{n-1}$.
Bounding the difference with \eqref{eq:kernel-bound} gives
$R_n\leq n(n-1)/(6\epsilon z^2)$, as claimed.
Finally, for $|s|\leq M<z$,
\[
 |C(s)-C_{\TM}(s)|
 \leq\frac{\delta|s|^2}{6\epsilon(z-M)^3}=O_M(z^{-3}),
\]
using $|e^{-\zeta sr}-1+\zeta sr|
\leq |s|^2r^2e^{Mr}/2$.
\end{proof}

For the classical tempered-stable convention
\cite{Rosinski2007,Massing2024}, write the jump-magnitude measure as
\[
 \rho_{\TM}(\dd r)=\delta_{\TM}
 \frac{e^{-\lambda_{\TM}r}}{r^{1+\alpha_{\TM}}}\dd r,
 \qquad r>0.
\]
The signed jumps are $-\zeta r$: negative for $\zeta=1$ and positive
for $\zeta=-1$. Thus the correspondence, retaining the branch sign, is
\begin{equation}\label{eq:cts-parameters}
  \alpha_{\TM}=1,\qquad
  \delta_{\TM}=\tauLN^2z=\delta,\qquad
  \lambda_{\TM}=z,\qquad \zeta=\sgn(k).
\end{equation}
Along the exact path $\delta/z=\tauLN^2$, the inverse mapping is
\[
 \alpha=\frac{1}{\delta_{\TM}+1/2},\qquad
 k=\begin{cases}
     \lambda_{\TM}+1,&\zeta=1,\\
     -\lambda_{\TM},&\zeta=-1.
   \end{cases}
\]
The tempering rate $\lambda_{\TM}>0$ is a magnitude; the additional
sign $\zeta$ specifies the jump direction and distinguishes the two branches.
Here $z$ controls exponential tempering: increasing $z$ suppresses
large jumps, while increasing $\delta$ at fixed $z$ increases the jump intensity. 
The centered law has finite moments of all orders. 
Keeping $\delta/z=\tauLN^2>0$ fixed preserves
$\Var(U_{\TM})=\tauLN^2$ as $z\to\infty$.

If $\xi=\zeta/z$ is a signed inverse-degree of freedom, the leading
cumulant factor is $(-\xi)^{n-2}$. All cumulants
of order greater than two therefore vanish at the lognormal boundary.
The $O(z^{-3})$ relative bound in \eqref{eq:cts-cumulants} uses the
exact path $\delta/z=\tauLN^2$. Mere convergence of that ratio, with
no rate, yields the limit theorem but not that relative error rate.

Replacing the centered log precision $U$ by $U_{\TM}$ in the
rescaled GSaS variable \eqref{eq:lnn-limit} defines the approximation
\begin{equation}\label{eq:tm-normal-ratio}
 X_{\TM}:=\frac{Z}{e^{U_{\TM}}}=Ze^{-U_{\TM}},
 \qquad Z\sim N(0,1),
\end{equation}
with $Z$ independent of $U_{\TM}$.

Equivalently, let $S$ be a centered, positive-jump tempered-stable
variable of index one (CTS1) with parameters $(\delta_{\TM},\lambda_{\TM})$.
The branch direction is then introduced by
$U_{\TM}\eqd-\zeta S$, giving $X_{\TM}\eqd Ze^{\zeta S}$.

Thus the ordinary branch ($\zeta=1$) uses $U_{\TM}=-S$ and the
return multiplier $e^S$, while the characteristic branch
($\zeta=-1$) uses $U_{\TM}=S$ and the multiplier $e^{-S}$.
The minus sign in \eqref{eq:tm-normal-ratio} comes from dividing by
the precision; $U_{\TM}$ already incorporates the branch sign.

Cumulant scaling and \eqref{eq:cts-cumulants} therefore give
$\kappa_1(S)=0$ and
\begin{equation}\label{eq:cts-positive-cumulants}
\begin{aligned}
 \kappa_n(S)&=(-\zeta)^n\kappa_n(U_{\TM})
 =\frac{(n-2)!\,\delta_{\TM}}{\lambda_{\TM}^{n-1}},
 \qquad n\geq2.
\end{aligned}
\end{equation}

We call the ratio $X_{\TM}$ the \emph{normal--tempered-stable ratio
of index one} (NTSR1). Its denominator is an exponentiated centered
tempered-stable variable. We introduce the name NTSR1 here to distinguish
this construction from the normal tempered-stable (NTS) distribution
described by Massing \cite{Massing2024}, which is a normal variance
mixture driven by a tempered-stable subordinator.

\subsection{Density-moment coordinates and the implied-log-variance diagram}

As $z\to\infty$ along the exact path $\delta/z=\tauLN^2$, the rescaled
GSaS variable $X'$ in \eqref{eq:lnn-limit} and its tempered-stable
approximation $X_{\TM}$ in \eqref{eq:tm-normal-ratio} both converge in
distribution to $X_{\LNN}$. The variance, excess kurtosis, and
standardized peak density of this limit are
\begin{equation}\label{eq:lnn-shape}
  \Var(X_{\LNN})=e^{2\tauLN^2},\qquad
  \gamma_2=3(e^{4\tauLN^2}-1),\qquad
  \SPD=\frac{e^{3\tauLN^2/2}}{\sqrt{2\pi}}.
\end{equation}

On the joint finite domain of \eqref{eq:gsas-shape}, we define the
density-moment coordinates
\begin{equation}\label{eq:coordinates}
  v_1=\frac14\log(1+\gamma_2/3),\qquad
  v_2=\frac23\log(\sqrt{2\pi}\,\SPD).
\end{equation}

This calibration is unique on the ranges spanned by the LNN family if
each coordinate depends only on its own statistic and equals $\tauLN^2$
on that family. The LNN boundary is therefore the diagonal
$v_1=v_2=\tauLN^2$, with the standard normal at the origin.

A central contribution of this work is the $(v_1,v_2)$ coordinate
system, which places both GSaS branches, their limiting shapes, and
empirical estimates on the same plane. Figure~\ref{fig:plane} in the
introduction illustrates these comparisons.

The coordinates combine $m(1),m(-2),m(-4)$ through
\begin{equation}\label{eq:coord-mellin}
  v_1=\tfrac14[\log m(-4)-2\log m(-2)],\qquad
  v_2=\tfrac23[\log m(1)+\tfrac12\log m(-2)].
\end{equation}

The relation between $\gamma_2$ and $\SPD$ discussed in Chapter~12 of
\cite{LihnBook} has a common large-$z$ form on both branches.
Near the LNN diagonal and away from the origin, the curves of constant
$k$ are approximately rays, shown in Figure~\ref{fig:plane}. 
The following lemma reproduces the result 
and gives their
leading-order slopes.

\begin{lemma}[Large-$z$ slope of the density-moment coordinates]\label{lem:coordinate-slope}
Let $0<\alpha<2$ and $\zeta=\sgn(k)$. As $z\to\infty$ on either branch,
the coordinates in \eqref{eq:coordinates} satisfy
\begin{equation}\label{eq:coordinate-slope}
  \frac{v_2}{v_1}
    =\mathcal{H}(z,\zeta)+O(z^{-2})
    =1-\frac{5\zeta}{3z}+O(z^{-2}),
\end{equation}
where $\mathcal{H}(z,\zeta):=(z-2\zeta)/(z-\zeta/3)$ and the error is uniform
in $\alpha$.
\end{lemma}

\begin{proof}
The integral for $\Delta_\alpha''$ in the proof of Lemma~\ref{lem:levy}
and the kernel bound \eqref{eq:kernel-bound}, with $\epsilon>1/2$, give
\[
  \begin{aligned}
    \Delta_\alpha''(x)&=\frac{\delta}{x}+O(\delta x^{-3}),\\
    \Delta_\alpha'''(x)&=-\frac{\delta}{x^2}+O(\delta x^{-4}),\\
    \Delta_\alpha^{(4)}(x)&=O(\delta x^{-3})
  \end{aligned}
\]
as $x\to\infty$, by differentiation under the integral.
Substitute $K(q)=\log m(q)$ from \eqref{eq:log-Mellin} into
\eqref{eq:coord-mellin}. The constant and linear terms cancel in both
coordinates. Taylor expansion of $\Delta_\alpha(z+\zeta q)$ at $z$
gives
\[
  \begin{aligned}
    v_1&=\Delta_\alpha''(z)-2\zeta\Delta_\alpha'''(z)
       +O(\delta z^{-3})
       =\frac{\delta}{z-2\zeta}+O(\delta z^{-3}),\\
    v_2&=\Delta_\alpha''(z)-\tfrac{\zeta}{3}\Delta_\alpha'''(z)
       +O(\delta z^{-3})
       =\frac{\delta}{z-\zeta/3}+O(\delta z^{-3}).
  \end{aligned}
\]
Since $\delta>0$, $v_1$ is positive for sufficiently large $z$.
Dividing the two expansions gives $v_2/v_1=\mathcal{H}(z,\zeta)+O(z^{-2})$.
Writing $\mathcal{H}(z,\zeta)=1-5\zeta/[3(z-\zeta/3)]$ and expanding in $1/z$
gives \eqref{eq:coordinate-slope}.
\end{proof}

On the ordinary branch, $z=k-1$ and $\zeta=1$ give
$\mathcal{H}(k-1,1)=(1-3/k)/(1-4/(3k))$. This agrees with the approximation in
Chapter~12 of \cite{LihnBook} when expressed in $(v_1,v_2)$ coordinates.

Along each constant-$k$ curve, $z$ and $\zeta$ are fixed. The first-order
slope in \eqref{eq:coordinate-slope} is therefore independent of $\alpha$,
which accounts for the approximately ray-shaped curves at large $|k|$.

Along a constant-$k$ curve with $k>3$ or $k<0$, the moments
$m(q)$ for $q=1,-2,-4$ tend to $2^{-\zeta q/2}$ as $\alpha\uparrow2$,
by \eqref{eq:fcm-moments}. Thus $(v_1,v_2)\to(0,0)$ by
\eqref{eq:coord-mellin}, and the variance-normalized GSaS law
converges to the standard normal by Proposition~\ref{prop:normal-limits}.
Along the LNN diagonal, $(v_1,v_2)=(\tauLN^2,\tauLN^2)$ approaches the
origin as $\tauLN^2\downarrow0$, and $X_{\LNN}=Ze^{\tauLN W}$
converges to $Z$.

The Gaussian limit at the origin is analogous to the limit for
standardized sums in the classical central limit theorem. Along both
paths here, the Gaussian limit arises as the mixing scale converges
to a constant.

For approximately symmetric data, the $(v_1,v_2)$ coordinates can guide the choice
of starting values for the GSaS shape parameters.
(Here $m(0)=1$ by normalization; $m(-1)$ and $m(-3)$ do not enter the coordinates.)

We summarize the two implied variances by their average,
\[
  R=\frac{v_1+v_2}{2}.
\]
This combines excess kurtosis and standardized peak density into a
single shape summary. Its contours are the straight lines
$v_1+v_2=2R$ shown in Figure~\ref{fig:plane}.
The Gaussian reference has $R=0$, while on the LNN boundary
$R=\tauLN^2$. 
These are the implied log-variance contours.

\subsection{The boundary of the continuous attainable region}
The asset-return examples in Figure~\ref{fig:plane} illustrate a large range
of empirical shapes represented by GSaS. However, finite GSaS parameters
do not cover the entire positive quadrant. 

\begin{figure}[tbp]
\centering
\includegraphics[width=\textwidth]{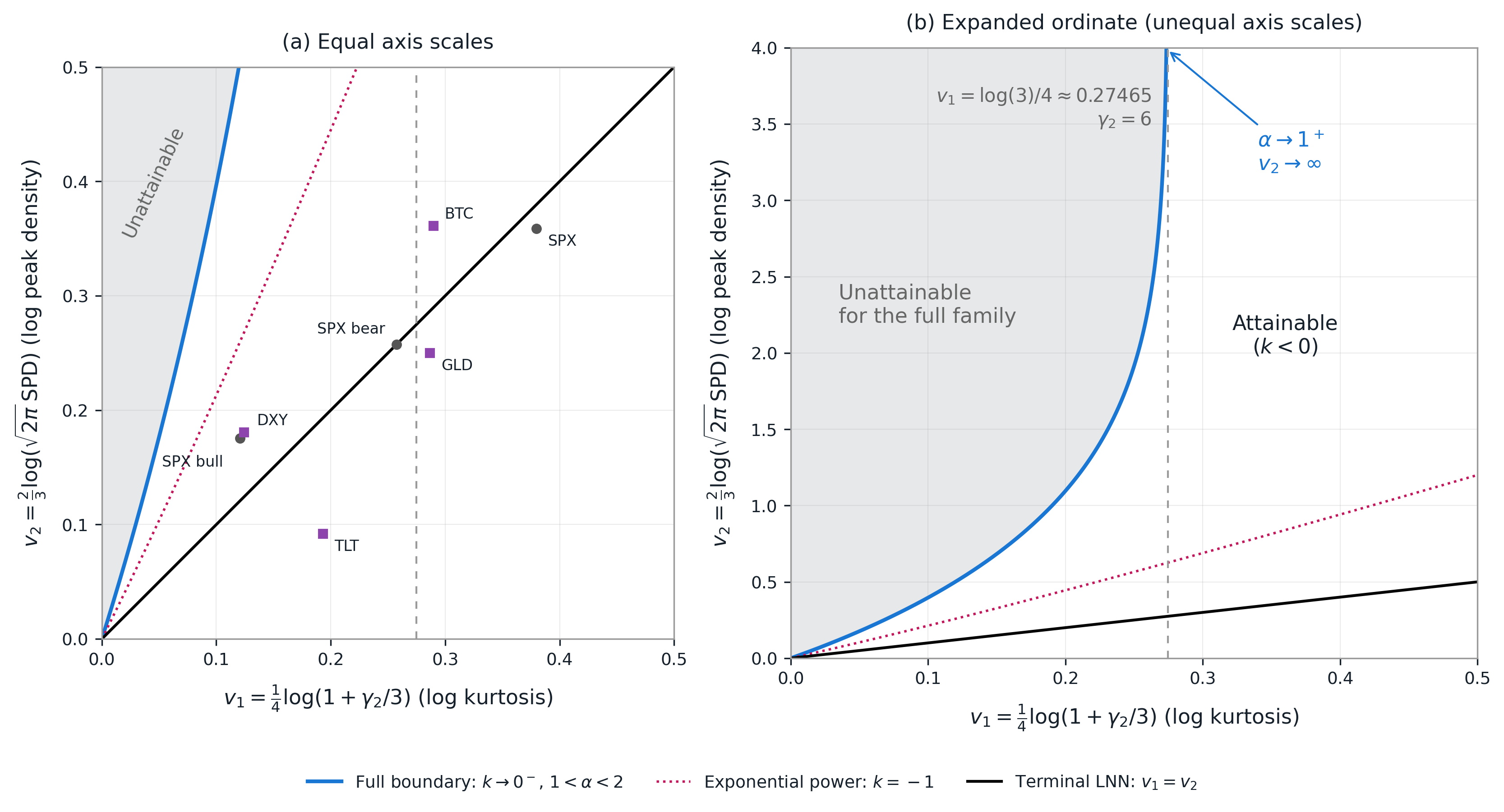}
\caption{The limiting boundary of the continuous attainable region in
density-moment coordinates, with the region beyond it shaded gray.
The blue boundary is the $k\to0^-$ limit in
\eqref{eq:coordinate-boundary}; the dotted magenta curve is $k=-1$,
and the black diagonal is the LNN boundary.
Panel (a) uses equal axis scales and includes the empirical points
from Figure~\ref{fig:plane}. Panel (b) expands the ordinate to show
the asymptote $v_1^*=\log(3)/4$. The blue and LNN boundaries are
limiting curves, excluded from the finite-parameter family.}
\label{fig:unattainable}
\end{figure}

For $0<\alpha<2$, the coordinates require both a finite
fourth moment and a finite peak density: $k>5-\alpha$ on the ordinary
branch and $|k|>\max(0,1-\alpha)$ on the characteristic branch.
Figure~\ref{fig:unattainable} shows the limiting boundary of the
continuous attainable region on the characteristic branch.

The blue curve in Figure~\ref{fig:unattainable} is the limiting boundary
$v_2=B(v_1)$. Taking $k\to0^-$ in \eqref{eq:coord-mellin} gives
\begin{equation}\label{eq:coordinate-boundary}
\begin{aligned}
 v_1=t(\alpha)&=\frac14\log\!\left[
       \frac{\alpha\Gamma(4/\alpha)}{2\Gamma(2/\alpha)^2}\right],\\
 v_2=B(t(\alpha))&=\frac13\log\!\left[
       \frac{2\Gamma(1-1/\alpha)^2\Gamma(2/\alpha)}{\pi\alpha}\right],
       \qquad 1<\alpha<2.
\end{aligned}
\end{equation}
To evaluate $B(v_1)$, solve the first line for $\alpha$ and substitute
that value into the second line. Both coordinates tend to zero as
$\alpha\uparrow2$. As $\alpha\downarrow1$, $t(\alpha)$ tends to
$v_1^*:=\log(3)/4\simeq0.27465$, while $B(t(\alpha))\to\infty$.

Panel (a) uses equal axis scales to compare this boundary with the
empirical points from Figure~\ref{fig:plane}. The black diagonal is
the shared LNN boundary. The dotted magenta exponential-power curve
$k=-1$ lies inside the continuous attainable region: allowing
$-1<k<0$ extends the family above it toward the blue curve.
The gray region beyond the blue curve is
\begin{equation}\label{eq:unattainable-region}
  0<v_1<v_1^*,\qquad v_2\geq B(v_1).
\end{equation}
Panel (b) expands the vertical scale to reveal the asymptote
$v_1=v_1^*$, corresponding to excess kurtosis $\gamma_2=6$.
In panel (a), GLD and BTC lie slightly to its right, while SPX bear
lies slightly to its left.

\section{Return distributions and SPX regimes}\label{sec:applications}

\subsection{Sources, sample periods, and fitting procedure}
The empirical illustrations are drawn from \cite{LihnBook}
and report descriptive distributional fits. They do not constitute an
out-of-sample evaluation. Return units, fitting objectives, and sample
periods are specified separately for each illustration.

Table~\ref{tab:data} gives the exact dates printed in the
coordinate-fit figures. These are daily simple returns. BTC and DXY
are restricted to NYSE trading days in the source study. The regime
labels partition the SPX sample; the bear-state endpoints denote
its first and last selected observations, not continuous bear status
throughout that interval.

\begin{table}[tb]
\centering\small
\caption{Sample periods and rounded coordinate-matched GSaS shapes
in the daily-return fits. All full asset samples end on
September 4, 2026. The shapes are printed values, not unrounded
estimation output.}
\label{tab:data}
\begin{tabular}{@{}lrrrll@{}}
\toprule
Series & $n$ & $\alpha$ & $k$ & First observation & Last observation\\
\midrule
GLD & 5,482 & 0.2629 & 14.58 & 2004-11-19 & 2026-09-04\\
TLT & 6,064 & 1.2214 & 4.80 & 2002-07-31 & 2026-09-04\\
BTC & 2,431 & 0.3451 & $-6.35$ & 2017-01-04 & 2026-09-04\\
DXY & 8,959 & 0.8760 & $-3.24$ & 1991-02-04 & 2026-09-04\\
SPX, full & 8,962 & 0.0993 & 28.15 & 1991-02-01 & 2026-09-04\\
SPX, bull & 5,966 & 0.8884 & $-3.26$ & 1991-02-01 & 2026-09-04\\
SPX, bear & 2,996 & 0.001286 & 3,021.82 & 1991-11-15 & 2026-04-07\\
\bottomrule
\end{tabular}
\end{table}

The symmetric fitting procedure first estimates excess kurtosis and
central density and transforms them by \eqref{eq:coordinates}.
It then solves \eqref{eq:coord-mellin} for $(\alpha,k)$ and
matches location and standard deviation. For sample central moments
$\widehat\mu_j=n^{-1}\sum_i(r_i-\bar r)^j$, the empirical excess
kurtosis is $\widehat\gamma_2=\widehat\mu_4/\widehat\mu_2^2-3$;
no finite-sample correction is used in these figures.

The bin-free central-density estimate uses empirical quantiles:
\begin{equation}\label{eq:quantile-density}
  \widehat f_h=
  \frac{2h}{\widehat Q(1/2+h)-\widehat Q(1/2-h)},\qquad
  h\in\{.04,.06,.08,.10,.12,.15,.20\}.
\end{equation}
The intercept from a least-squares regression of $\widehat f_h$ on
$1,h^2$ estimates the central density. Its product with the sample
standard deviation estimates $\SPD$. For a symmetric unimodal law
this is peak density; for asymmetric data it is only a central-density
estimate. This procedure avoids histogram-bin choices, but it still
has smoothing and sampling error. Points outside the model's
coordinate image have no exact coordinate match.

\subsection{Central concentration and tail weight across assets}
\begin{figure}[p]
\centering
\includegraphics[width=\textwidth]{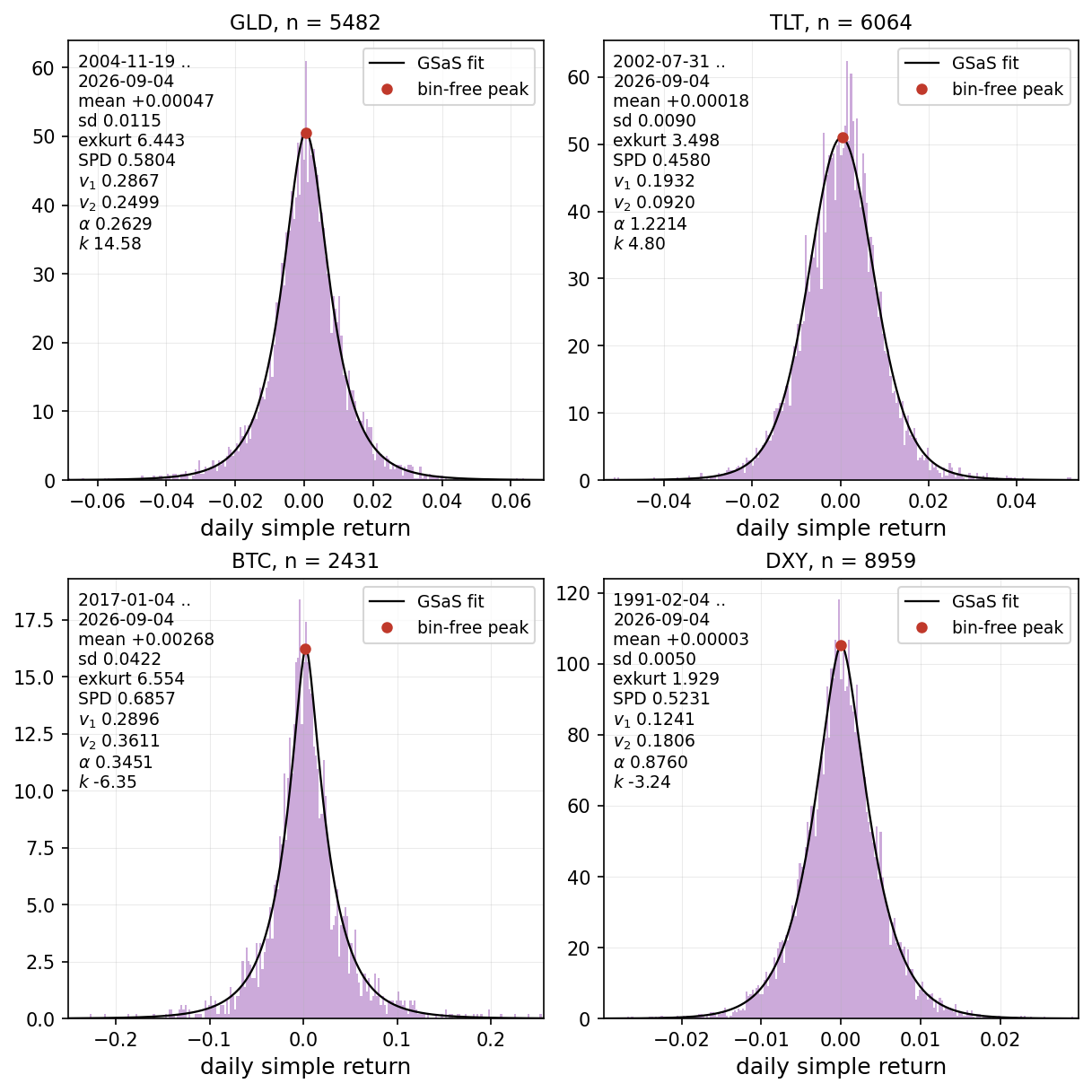}
\caption{Coordinate-matched symmetric GSaS densities and daily
simple-return histograms: GLD, November 19, 2004--September 4, 2026;
TLT, July 31, 2002--September 4, 2026; BTC, January 4, 2017--September
4, 2026; DXY, February 4, 1991--September 4, 2026. Red markers are
quantile-spacing central-density estimates. Source: \cite{LihnBook},
Chapter~12.}
\label{fig:assets}
\end{figure}

Figure~\ref{fig:assets} shows the resulting fits to GLD
(November 19, 2004--September 4, 2026), TLT
(July 31, 2002--September 4, 2026), BTC
(January 4, 2017--September 4, 2026), and DXY
(February 4, 1991--September 4, 2026).
GLD and TLT lie on the positive branch, while BTC and DXY lie on
the negative branch. The latter need not have small excess kurtosis:
a light-tailed distribution can have a concentrated center and
substantial finite kurtosis. The fitted values concern the full
shape, not a classification into merely thin or fat tails.

For example, the GLD sample has excess kurtosis $6.443$
and $\SPD=0.5804$. A Student law matching that kurtosis has
$k=4+6/6.443\simeq4.93$ and a standardized peak of about $0.492$.
The fractional family can match both reported summaries. This
illustrates the purpose of the second shape parameter.

\subsection{SPX, its regimes, and proximity to the LNN boundary}

\begin{figure}[tbp]
\centering
\includegraphics[width=\textwidth]{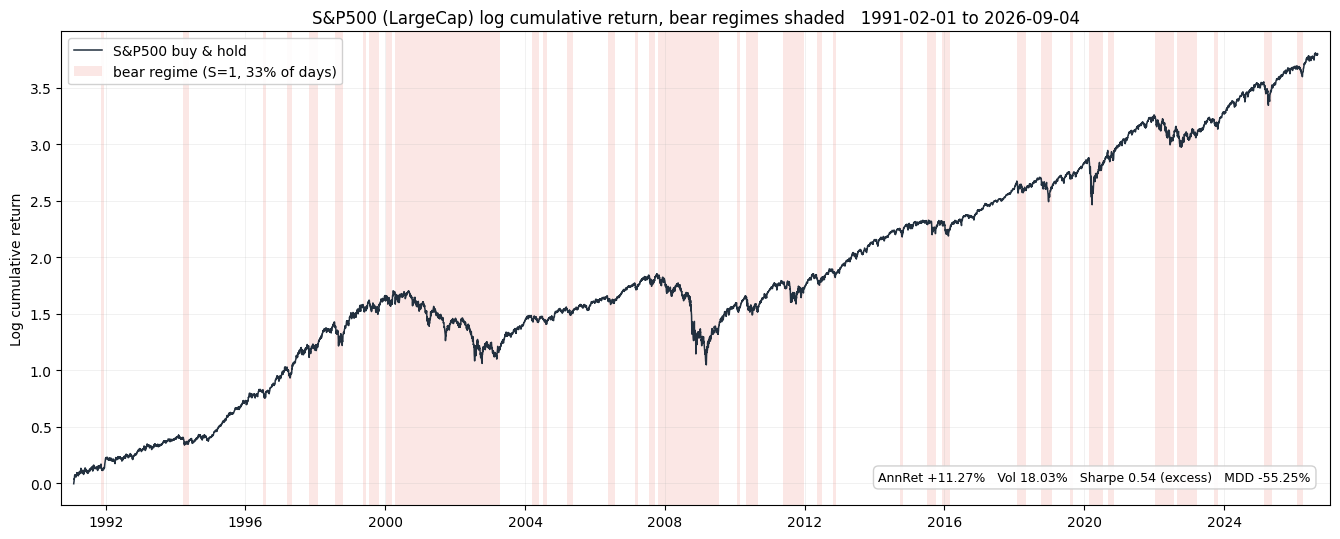}
\caption{SPX cumulative log return with jump-model bear labels,
February 1, 1991--September 4, 2026. Labels define the subsamples
used for the regime fits; they are model assignments, not observed
economic ground truth. The sample contains 35 bear episodes.}
\label{fig:regime-history}
\end{figure}

The SPX coordinate study uses 8,962 daily simple returns from
February 1, 1991 to September 4, 2026. We split the sample into bull and
bear regimes using the statistical jump model described by Shu et
al.~\cite{ShuYuMulvey2025}. The model groups days using features derived
from past returns and penalizes switches between states to favor
persistent regimes. The resulting partition assigns
5,966 observations to the bull state and 2,996 to the bear state;
the latter's selected observations run from November 15, 1991 to
April 7, 2026. Figure~\ref{fig:regime-history} displays the labels
on the cumulative return history. The partition contains 35 bear episodes. Its rounded transition matrix is
\begin{equation}\label{eq:transition}
  P=\begin{pmatrix}0.9940&0.0060\\0.0116&0.9884\end{pmatrix},
  \qquad \pi\simeq(0.6591,0.3409).
\end{equation}
That is, roughly two-thirds of the trading days in the
sample were classified as bull. 

\begin{figure}[tbp]
\centering
\includegraphics[width=\textwidth]{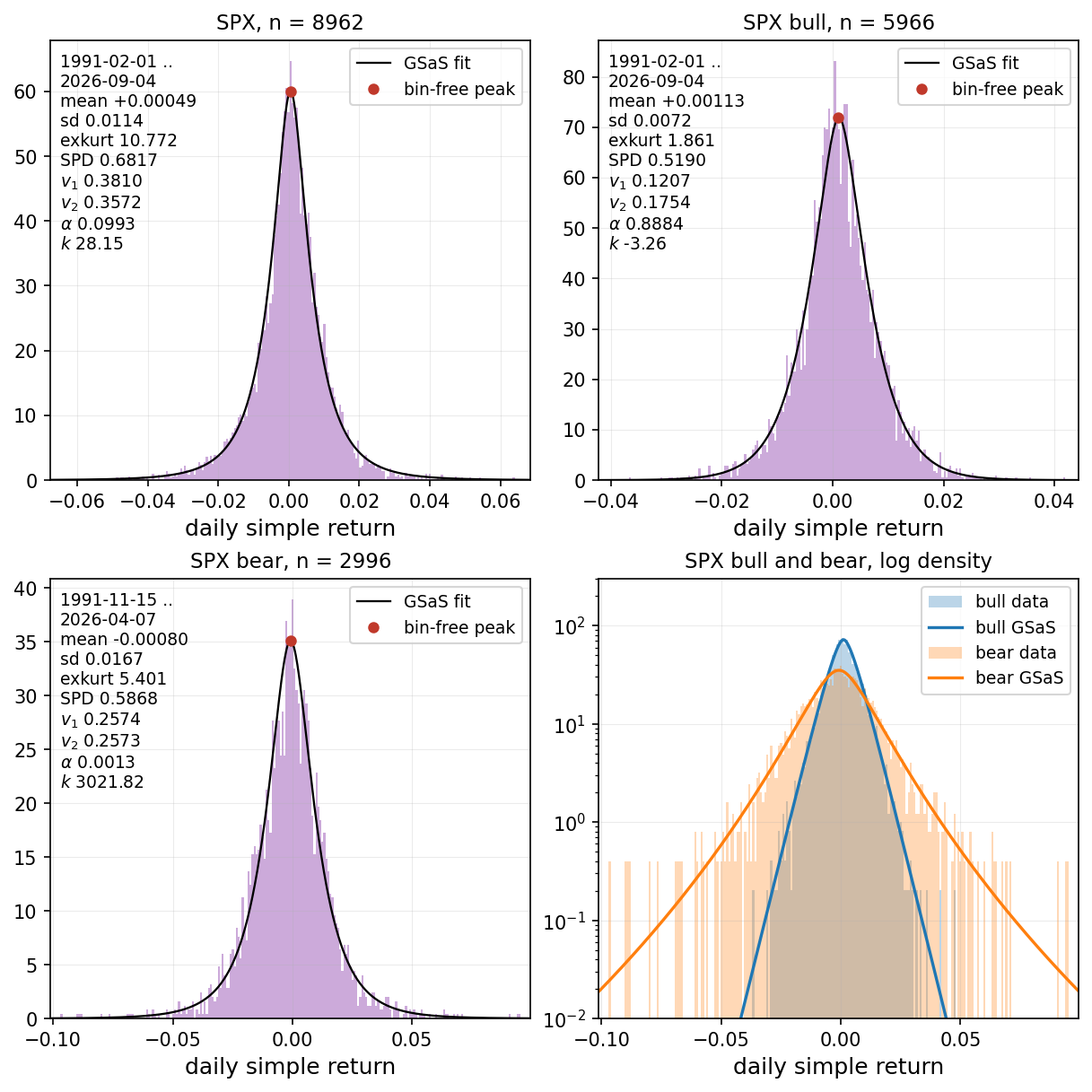}
\caption{GSaS coordinate fits for SPX daily simple returns:
full sample, February 1, 1991--September 4, 2026 ($n=8962$);
bull observations selected within that period ($n=5966$);
and bear observations, November 15, 1991--April 7, 2026 ($n=2996$).
The lower-right panel compares the two state densities on a log
scale. Source: \cite{LihnBook}, Chapter~12.}
\label{fig:spx-gsas}
\end{figure}

In Figure~\ref{fig:spx-gsas}, the full sample has excess kurtosis
$10.772$ and $\SPD=0.6817$. The bull subset has $1.861$ and
$0.5190$, while the bear subset has $5.401$ and $0.5868$.

The bull fit lies on the negative-$k$ branch. Its coordinates lie above
the LNN diagonal ($v_2>v_1$), so standardized peak density implies a
larger log-variance than excess kurtosis does.

The bear coordinates
are $(v_1,v_2)\simeq(0.2574,0.2573)$, almost on the LNN diagonal.
The reported GSaS fit has $\alpha\simeq0.001286$ and $k\simeq3021.82$.
At this precision, the fitted excess kurtosis rounds to $5.401$.
These values place the fit near the LNN boundary, where the single
parameter $\tauLN^2$ governs the limiting shape.

\begin{figure}[tbp]
\centering
\includegraphics[width=\textwidth]{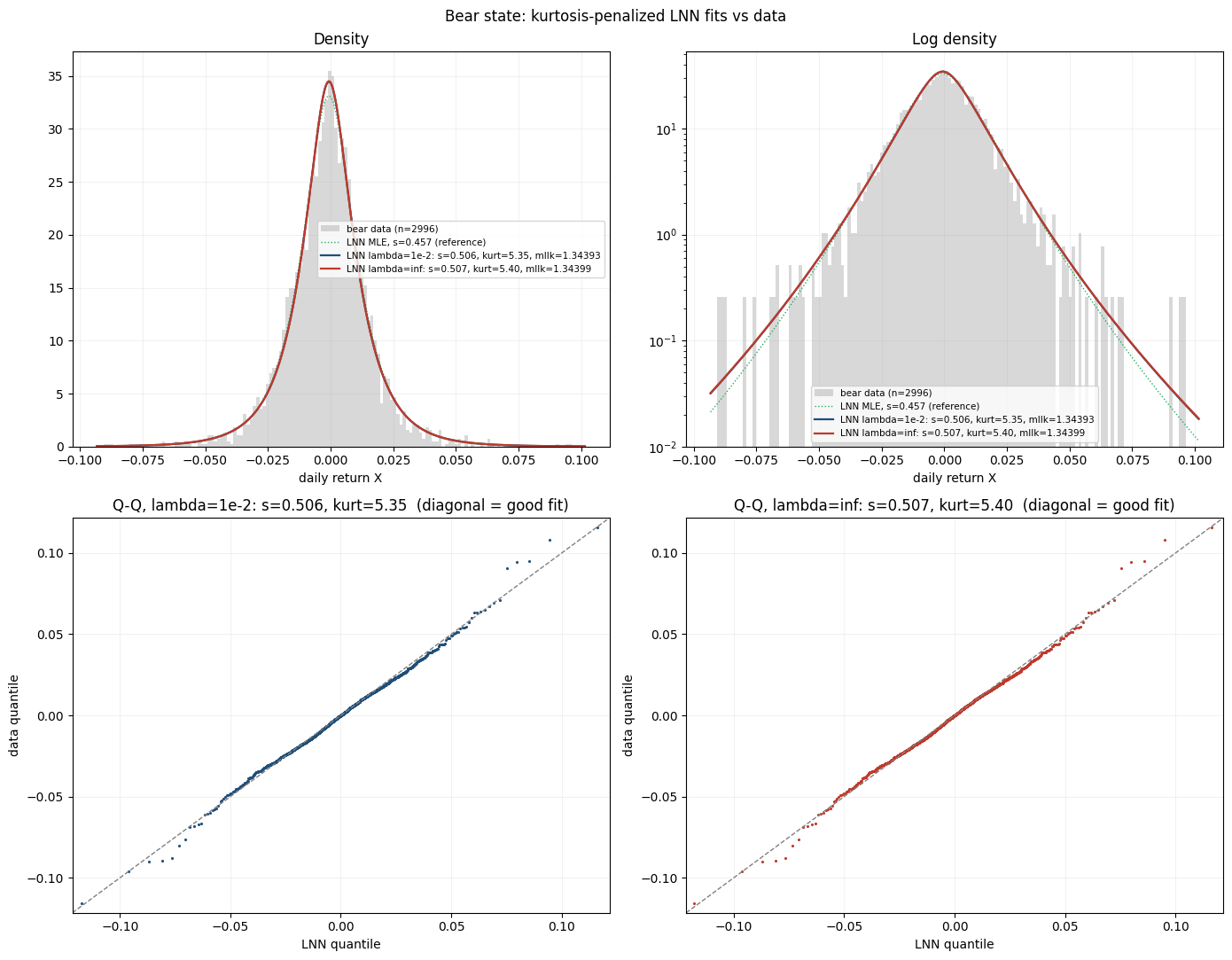}
\caption{LNN fits to the 2,996 SPX bear-state returns selected
between November 15, 1991 and April 7, 2026 from the parent sample
February 1, 1991--September 4, 2026. The source figure compares
unpenalized likelihood ($\tauLN=0.457$) with kurtosis-penalized
($\tauLN=0.506$) and kurtosis-matched ($\tauLN=0.507$) fits, including
Q--Q diagnostics. Location and scale are fitted separately from
$\tauLN$.}
\label{fig:bear-lnn}
\end{figure}

Hence, we use LNN to fit the bear-state, as shown in Figure~\ref{fig:bear-lnn}.
The reported LNN log-standard deviations are $\tauLN=0.457$ for
unpenalized maximum likelihood, $0.506$ for a kurtosis-penalized fit,
and $0.507$ for matching excess kurtosis $5.40$. The latter is
consistent with $\tauLN^2=\tfrac14\log(1+5.40/3)\simeq0.2574$.

The three fits agree closely near the center and across most quantiles.
Their main differences occur in the sparsely sampled tails. This
agreement supports describing the bear-state returns with a single
LNN shape parameter $\tauLN$, alongside location and scale.

\section{Discussion}\label{sec:discussion}

The parameter mapping identifies the positive fractional families as
scaled powers of polynomially tilted positive stable variables. It relates
the degrees-of-freedom parameter to the tilt exponent and makes the
conditions for moment existence explicit. An independent Gaussian
numerator yields GSaS, whose square has a fractional-F distribution.
This construction unifies the symmetric stable, Student's $t$, and
exponential-power laws and describes how the shape parameters determine
tail behavior.

Under the joint small-$\alpha$, large-$|k|$ limit, deterministic rescaling
gives the positive- and negative-degrees-of-freedom branches a common
lognormal-normal (LNN) boundary. The centered logarithm of the
fractional-chi precision has an explicit L\'evy representation.
Its L\'evy measure establishes infinite divisibility, explains the
Gaussian limit in log space, and yields a controlled classical
tempered-stable approximation of index one. These results concern the
logarithmic mixing variable; they do not by themselves establish infinite
divisibility of the GSaS return law.

The empirical illustrations show how the two shape parameters can jointly
match excess kurtosis ($v_1$) and standardized peak density ($v_2$) over the specified data periods.
These empirical results are descriptive. The fitted laws can serve as
emission distributions in regime-switching models and can generate
synthetic returns by regime for training predictive models.

We reserve the skew-normal (GAS--SN) extension 
and multivariate elliptical construction for
subsequent papers. These replace the standard normal numerator in
\eqref{eq:gsas} with a zero-location skew-normal vector
$Z\sim\mathrm{SN}_d(0,\bar\Omega,\boldsymbol{\beta})$, independent of
the fractional-chi precision, where $\bar\Omega$ is a $d\times d$
correlation matrix and $\boldsymbol{\beta}\in\mathbb R^d$ controls skewness.
See Chapters 12, 14, and 15 of \cite{LihnBook}.

\appendix
\section{Sources and computational availability}\label{sec:provenance}

This paper presents a concise treatment of selected topics from the author's
online book \emph{Introduction to the Fractional Distribution Families} \cite{LihnBook}.
The book's Chapters 6--9 provide the positive families and
mixtures, and Chapter 12 the univariate constructions and logarithmic limits.

The related literature serves several distinct roles.
Devroye \cite{Devroye2009} gives the
positive stable sampling representation.
Devroye and James
\cite{DevroyeJames2014} supply the Mellin-transform and
stable-variable calculus. 
Massing \cite{Massing2024} supplies the
classical tempered-stable parameter convention relevant to \eqref{eq:cts-parameters}.
Carr et al.\ \cite{Carr2007} supply
financial context for infinite divisibility, self-decomposability,
and stochastic time changes.

Reference implementations in python are available at
\url{https://github.com/slihn/gas-impl}.

\end{document}